\pdfoutput=1
\documentclass[journal,twoside,web]{latex_classes/ieeecolor}
\usepackage{latex_classes/generic}
\usepackage{cite} 
\usepackage{amsmath,amssymb,amsfonts}
\usepackage{algorithmic}
\usepackage{graphicx}
\usepackage{algorithm}
\usepackage{hyperref}
\hypersetup{hidelinks}
\usepackage{textcomp}
\def\BibTeX{{\rm B\kern-.05em{\sc i\kern-.025em b}\kern-.08em
    T\kern-.1667em\lower.7ex\hbox{E}\kern-.125emX}}

\usepackage{amsmath, amssymb}
\usepackage[capitalise]{cleveref}
\usepackage{graphicx}

\usepackage{xcolor}

\usepackage[colorinlistoftodos, textwidth=\marginparwidth]{todonotes}

\crefname{equation}{}{}
\crefname{assumption}{Assumption}{Assumptions}

\newtheorem{assumption}{Assumption}
\newtheorem{definition}{Definition}
\newtheorem{lemma}{Lemma}
\newtheorem{theorem}{Theorem}
\newtheorem{corollary}{Corollary}
\newtheorem{remark}{Remark}

\newcommand{\bbX}{\mathbb{X}}
\newcommand{\bbU}{\mathbb{U}}
\newcommand{\bbR}{\mathbb{R}}
\newcommand{\bbI}[2]{\mathbb{I}_{#1}^{#2}}
\newcommand{\bfu}{\mathbf{u}}

\newcommand{\calU}{\mathcal{U}}
\newcommand{\calZ}{\mathcal{Z}}

\newcommand{\calK}{\mathcal{K}}

\definecolor{myDarkBlue}{RGB}{0,0,139}

\usepackage{xcolor}

\begin{document}
\title{Policy-Guided Model Predictive Control}
\author{Salim Msaad and Robert D. McAllister
    \thanks{The authors are with the Delft Center for Systems and Control, 
    Delft University of Technology, 2628 Delft, The Netherlands (e-mail: 
    \{s.msaad, r.d.mcallister\}@tudelft.nl).}
    }
\maketitle



\begin{abstract}
Model predictive control (MPC) commonly uses steady-state-based terminal costs and constraints to ensure closed-loop stability and performance.
However, relying on steady-state-based terminal ingredients has two main drawbacks.
First, a steady state may be unavailable or undesirable.
Second, the terminal constraint may make the MPC problem infeasible if the terminal region is unreachable within the prediction horizon.
This paper introduces Policy-Guided MPC, a framework that addresses these limitations by designing terminal costs and constraints from an available suboptimal control policy.
Specifically, the terminal region is centered at a state reached by rolling out the policy, and the terminal cost penalizes deviations from this state.
This construction requires neither a steady state nor a reference trajectory.
We show recursive feasibility and derive performance bounds with respect to the guiding policy.
Asymptotic stability is also established.
Two numerical examples involving obstacle avoidance and energy management show that the framework improves performance while overcoming limitations associated with terminal ingredients derived from steady states.
\end{abstract}

\section{Introduction}
Model predictive control (MPC) can effectively and systematically handle constraints and multivariable systems while optimizing performance \cite{rawlingsModelPredictiveControl2017,garciaModelPredictiveControl1989}.
At each time step, MPC solves an optimal control problem over a finite horizon and applies only the first input in the optimal control sequence.
The stage cost dictates the objective of MPC, with tracking formulations defining this cost as a positive definite function with respect to a target steady-state (or reference trajectory) \cite{mayneConstrainedModelPredictive2000}.
Economic MPC instead uses a cost function based directly on a performance metric for the system, such as energy consumption, production throughput, or economic profit.

As this performance metric is not necessarily positive definite, economic MPC introduces additional challenges.
For economic MPC, bounds on the average closed-loop stage cost are the focus of many theoretical results and asymptotic stability can be established under suitable strict dissipativity and regularity assumptions \cite{diehlLyapunovFunctionEconomic2011,angeliAveragePerformanceStability2012}.
Terminal costs and constraints can be designed to achieve these desired closed-loop properties, based on either a fixed steady state or reference trajectory for the system \cite{amritEconomicOptimizationUsing2011,risbeckEconomicModelPredictive2020}.

Generalized terminal ingredients offer an alternative approach to terminal constraint design, in which the terminal steady state is left as a free variable rather than fixed in advance.
This allows any admissible fixed point to serve as the terminal constraint \cite{ferramoscaMPCTrackingOptimal2008,fagianoGeneralizedTerminalState2013}, and can be combined with a self-tuning terminal cost \cite{mullerEconomicModelPredictive2013,mullerPerformanceEconomicModel2014}.
These ingredients enlarge the feasibility set without requiring computation of the optimal steady state.
However, terminal constraint design still relies on steady states, and performance guarantees remain relative to the optimal steady state.

For economic MPC without terminal constraints, Grüne \cite{gruneEconomicRecedingHorizon2013} provides closed-loop stability and near-optimal performance guarantees under stronger assumptions based on controllability and turnpike properties.
This approach is later extended to optimal infinite-horizon trajectories, provided they satisfy an infinite-horizon turnpike property \cite{gruneRelationTurnpikeProperties2017}.
In both cases, sufficiently long prediction horizons are required, which can lead to prohibitive computational costs.

Although all the results discussed above provide a strong foundation for stability and performance guarantees in economic MPC, relying on a steady state to design terminal costs and constraints can be severely restrictive.
In this paper, we focus on two of the most significant limitations of this approach.
The first concerns \emph{feasibility}: when the initial state is far from the optimal steady state, the prediction horizon may be too short for the system to reach the terminal region, making the MPC problem infeasible at initialization.
The second concerns \emph{performance}: for a broad class of control problems, operating at a steady state, even the optimal one, yields significantly suboptimal closed-loop performance.

This work addresses these two limitations by using an existing control policy.
In many applications, a suboptimal control policy that achieves modest performance is already available or can be designed easily.
We are particularly interested in applications where this policy performs significantly better than operation at the optimal steady state.
Such a policy may be obtained from existing control algorithms, expert heuristics, or reinforcement learning \cite{suttonReinforcementLearningIntroduction2020}.
We introduce Policy-Guided MPC (PG-MPC), a framework that uses this policy to design terminal costs and constraints without relying on a steady state.
Unlike existing approaches to terminal cost and constraint design, PG-MPC provides closed-loop performance guarantees relative to the chosen \textit{policy} rather than a steady state.

\subsection{Related Work}
By drawing its terminal ingredients from a control policy rather than a steady state, PG-MPC relates instead to broader effort to combine MPC with policies or value functions obtained from data.
Much of this effort has centered on the integration of MPC and reinforcement learning (RL), as the two paradigms offer complementary strengths \cite{reiterSynthesisModelPredictive2025,bertsekasModelPredictiveControl2024}.
A recurring theme in this line of work is the pairing of an optimization-based controller with a learned policy or value function to improve closed-loop decision making \cite{bankerLocalGlobalLearningInterpretable2025,lowreyPlanOnlineLearn2019}.

Within this direction, a prominent strategy is to approximate the infinite-horizon optimal value function offline and employ it as the terminal cost of the MPC problem.
Such approximations have been obtained through supervised learning of the cost-to-go \cite{abdufattokhovLearningConvexTerminal2021,abdufattokhovLearningLyapunovTerminal2024,baltussenValueFunctionApproximation2025,chatzikiriakosLearningSoftConstrained2024}, approximate dynamic programming and value iteration \cite{beckenbachApproximateInfinitehorizonPredictive2022,moreno-moraPredictiveControlLearningBased2023,zhongValueFunctionApproximation2013}, the reuse of intermediate planning data structures \cite{hatchValuePlanningInfiniteHorizon2021}, and inverse-optimization techniques that impute a cost function from observed near-optimal behavior \cite{keshavarzImputingConvexObjective2011}.
A learned terminal cost of this kind allows the prediction horizon to be shortened while preserving closed-loop stability and recovering near-optimal performance \cite{baltussenValueFunctionApproximation2025}.
Two features are common to these methods: performance is benchmarked against the optimal infinite-horizon cost, and the terminal cost is obtained through an offline learning or approximation phase.

Mittal \textit{et al.} \cite{mittalNeuralLyapunovModel2021} starts from a sub-optimal demonstrator policy and learns a neural Lyapunov function as the terminal cost, with the aim of recovering or extending the policy's region of stability.
The guarantee it provides, however, concerns stability rather than a closed-loop performance bound relative to the demonstrator, and the terminal cost is still learned offline from the policy's data.
Ghezzi et al. \cite{ghezziRolloutThenOptimize} likewise begin from a learned policy, using its rollout to warm-start an MPC problem and refining it with a single Newton step; they bound the suboptimality of the result relative to the optimal MPC solution rather than the policy, and the policy enters only as an initial guess rather than through analytically constructed terminal ingredients.

No existing method constructs terminal ingredients analytically from a given policy and certifies, through a formal closed-loop performance bound, that the resulting controller performs no worse than the policy itself.

\subsection{Contribution}
The main contributions of this work are fourfold.
First, we introduce the PG-MPC framework, which constructs terminal costs and constraints from a sub-optimal guiding policy without requiring any steady state.
Second, we establish transient and asymptotic performance bounds relative to the guiding policy for both discounted and undiscounted objectives, with the guarantee that PG-MPC performs no worse than the policy.
Third, we prove asymptotic stability for the case in which the policy is convergent to the origin.
Fourth, we propose two methods for constructing terminal ingredients satisfying the nominal assumptions and validate the framework on two numerical examples addressing the feasibility and performance limitations identified above.

\subsection*{Notation}
Let $\bbR$ and $\bbR_{\geq 0}$ denote the sets of real and nonnegative real numbers, respectively. Given two integers $a\leq b$, we denote integer interval $\bbI{a}{b}:=\{a,a+1,\dots,b\}$ and $\bbI{a}{\infty}$ denotes the set of integers greater than or equal to $a$. The Euclidean norm of a vector $x\in\bbR^n$ is denoted by $|x|$. For $c\in\bbR^q$ and $r>0$, let $\mathbb B_r(c):=\{x\in\bbR^q\mid |x-c|<r\}$ denote the open ball of radius $r$ centered at $c$, and let $\mathbb B_r:=\mathbb B_r(0)$. A function $\alpha:\bbR_{\geq 0}\rightarrow\bbR_{\geq 0}$ is of class $\calK$ if it is continuous, strictly increasing, and satisfies $\alpha(0)=0$; it is of class $\calK_\infty$ if, in addition, it is unbounded. A function $\beta:\bbR_{\geq 0}\times\bbI{0}{\infty}\rightarrow\bbR_{\geq 0}$ is of class $\calK\mathcal{L}$ if, for each fixed $k\in\bbI{0}{\infty}$, $\beta(\cdot,k)$ is of class $\calK$ and, for each fixed $s\in\bbR_{\geq 0}$, $\beta(s,\cdot)$ is nonincreasing and satisfies $\lim_{k\rightarrow\infty}\beta(s,k)=0$.

\section{Policy-Guided Model Predictive Control}

\subsection{Problem Formulation}
We consider the discrete-time dynamical system
\begin{equation}\label{eq:f}
    x^+ = f(x,u) \qquad f:\bbX\times\bbU\rightarrow\bbR^n
\end{equation}
in which $x\in\bbX\subseteq\bbR^n$ is the state and $u\in\bbU\subseteq\bbR^m$ is the input. 
Here, $\bbX$ and $\bbU$ denote the state and input constraint sets, respectively.
For this system, we consider the stage cost $\ell:\bbX\times\bbU\rightarrow\bbR$ to quantify the cost of each state-input pair.
We make the following standard regularity assumption for the system and stage cost.

\begin{assumption}[Continuity, compactness, and lower bound]\label{as:cont_f_ell_closed_compact}
    Functions $f(\cdot)$ and $\ell(\cdot)$ are continuous, $\bbX$ is closed, and $\bbU$ is compact.
    Moreover, the stage cost is lower bounded by a constant $\ell_{\min}\in\bbR$, i.e.,
    $\ell(x,u) \geq \ell_{\min} \ \forall (x,u)\in\bbX\times\bbU$.
\end{assumption}
\vspace{0.5em}

Note that we do not require the stage cost to be nonnegative or positive definite ($\ell_{\min}$ may be negative), which accommodates economic and sign-indefinite stage costs.
Performance is quantified by the infinite-horizon discounted cost function, with discount factor $\gamma\in(0,1]$, from an initial state $x(0)$: $\sum_{k=0}^{\infty} \gamma^k \ell(x(k), u(k)) \ \textnormal{s.t.} \ \cref{eq:f}$.

\subsection{Available policy}
We assume that an initial sub-optimal policy $\pi(\cdot)$ is already available for the system. 
This policy may be obtained from existing control algorithms, prior domain expertise, or reinforcement learning. Restrictions on the policy are minimal (see \cref{as:policy_constr_satisf_and_finite}), but a crucial practical requirement in the proposed framework is that evaluating this policy is computationally efficient. 

Let $\phi_{\pi}(k;x)$ denote the state at time $k$ given the initial state $x$ for the autonomous, closed-loop system $x^+=f(x,\pi(x))$. 
We define the realized stage cost along the guiding policy's closed-loop trajectory as $\ell_\pi(k;x) := \ell(\phi_\pi(k;x),\pi(\phi_\pi(k;x)))$.
For this policy, the value function $J_{\pi}(x)$ is defined as
\begin{equation*}
    J_{\pi}(x) := \sum_{k=0}^{\infty}\gamma^k\ell_\pi(k;x).
\end{equation*}
and, by definition, satisfies the Bellman equation
\begin{equation*}
    J_{\pi}(x) = \ell(x,\pi(x)) + \gamma J_{\pi}(f(x,\pi(x))) \quad \forall x\in\bbX.
\end{equation*}
We make the following assumption for this policy. 
\begin{assumption}[Policy assumptions]\label{as:policy_constr_satisf_and_finite}\,
    \begin{itemize}
        \item The policy is state and input constraint-satisfying, i.e. $\pi(x)\in\bbU, f(x,\pi(x))\in\bbX \ \forall x\in\bbX$.
        \item For every $x\in\bbX$, the series defining $J_{\pi}(x)$ converges to a finite value, and $J_\pi(\cdot)$ is lower bounded by a constant $b_\pi\in\bbR$, i.e.,
        $ b_\pi \leq J_{\pi}(x) < \infty \ \forall x\in\bbX$
    \end{itemize}
\end{assumption}
\vspace{0.5em}

The first assumption simply requires the policy to be ``safe'', keeping the state and input within their respective constraint sets.
The second assumption requires the infinite-horizon cost of the policy to be well defined and finite.
For $\gamma<1$, this is largely automatic since $\ell(\cdot)\geq\ell_{\min}$ by \cref{as:cont_f_ell_closed_compact}.
For $\gamma=1$, convergence requires the stage cost to vanish along the policy rollout (e.g., because the policy drives the system to a zero-cost steady state or region) fast enough for the undiscounted sum to converge.\footnote{When the policy instead settles at a nonzero asymptotic average cost, one may subtract this average from $\ell(\cdot)$ to render $J_\pi(\cdot)$ finite. 
}

\subsection{Policy-Guided MPC Framework}\label{subsec:pgmpc_framework}
In conventional MPC methods, terminal costs and constraints are constructed based on a steady-state or fixed reference trajectory, defined a priori for the system. 
Policy-guided MPC instead actively constructs and modifies these terminal costs and constraints based on the available policy.
Specifically, we define the terminal cost $V_f(x,x_f)$ and the terminal constraint set $\bbX_f(x_f)$ with respect to a central point $x_f\in\bbX$ that is updated at each time step using the available policy $\pi(\cdot)$.
The terminal cost and constraint are designed to satisfy the following assumption.
\begin{assumption}[Terminal cost and constraint]\label{as:terminal_cost_and_region}
    The terminal region $\bbX_f(x_f)$ is a compact subset of $\bbX$ that contains $x_f$.
    The terminal cost $V_f:\bbX\times\bbX\rightarrow\bbR$ is continuous and satisfies the following properties for any $x_f\in\bbX$:
    \begin{subequations}
        \begin{align}
            &V_f(x,x_f) \geq J_\pi(x) - J_\pi(x_f) \quad\quad \forall x\in\bbX_f(x_f) \label{eq:terminal_cost_and_region_lower_bound} \\
            &V_f(x_f,x_f) = 0 \label{eq:terminal_cost_and_region_zero_at_center}
        \end{align}
    \end{subequations}
\end{assumption}
\vspace{0.5em}

This assumption requires the terminal cost $V_f(x,x_f)$ to upper bound the difference $J_\pi(x)-J_\pi(x_f)$ between the costs incurred by the guiding policy starting from $x$ and $x_f$.
\Cref{as:terminal_cost_and_region} supplants, and differs fundamentally from, the terminal cost assumption commonly used in economic MPC \cite{amritEconomicOptimizationUsing2011}, which is based on a cost decrease condition. This condition is central to our framework, as it enables the derivation of closed-loop performance guarantees relative to the policy $\pi(\cdot)$.

If such a policy $\pi(\cdot)$ is available, \cref{as:terminal_cost_and_region} is considerably more convenient to work with than a cost decrease condition, since it only requires the terminal cost to upper bound the policy value difference $J_\pi(x)-J_\pi(x_f)$: this can always be satisfied, e.g., by sufficiently penalizing deviations from $x_f$.
Moreover, unlike in common economic MPC results, the terminal region $\bbX_f(x_f)$ is not required to be positive invariant under $\pi(\cdot)$; the terminal regions sole purpose is to ensure that \cref{eq:terminal_cost_and_region_lower_bound} holds, providing more design flexibility. 
The closed-loop guarantees are established in \cref{sec:performance_guarantees,sec:stability}, while in \cref{sec:constructing_terminal_ingredients} we propose multiple constructions of the terminal ingredients that satisfy this assumption.

For a horizon $N\geq 1$, let $\hat{\phi}(k;x,\mathbf{u})$ denote the predicted state at time $k\in\bbI{0}{N}$ for the dynamics in \cref{eq:f} given the initial state $x\in\bbX$ and the input trajectory $\bfu=(u(0),u(1),\dots,u(N-1))\in\bbU^N$. 
We then define the PG-MPC objective function $V_N:\bbX\times\bbX\times\bbU^N\rightarrow\bbR$ as:
\begin{equation*}
\begin{aligned}
    V_N(x,x_f,\bfu) := {} \sum_{k=0}^{N-1} \gamma^k\ell(&\hat{\phi}(k;x,\bfu),u(k)) \\
    & + \gamma^N V_f(\hat{\phi}(N;x,\bfu),x_f)
\end{aligned}
\end{equation*}
The input constraint set is defined as all feasible input trajectories that drive the system from the initial state $x$ to the terminal region $\bbX_f(x_f)$, while satisfying the state constraints at all intermediate time steps:
\begin{equation*}
    \calU_N(x,x_f) := \left\{\bfu\in\bbU^N \;\middle|\; \begin{array}{l}
        \hat{\phi}(k;x,\bfu)\in\bbX \quad \forall k\in\bbI{0}{N-1}, \\
        \hat{\phi}(N;x,\bfu)\in\bbX_f(x_f)
    \end{array}\right\}
\end{equation*}
The feasible set for the pair $(x,x_f)$ is then defined as all pairs that result in a non-empty input constraint set: $\calZ_N := \{(x,x_f)\in\bbX\times\bbX \mid \calU_N(x,x_f)\neq\emptyset\}.$
Policy-guided MPC solves the following optimization problem at each time step:
\begin{equation}\label{eq:pgmpc}
    V_N^0(x,x_f) := \min_{\bfu\in\calU_N(x,x_f)} V_N(x,x_f,\bfu)
\end{equation} 
and the optimal solution to this problem is denoted as
\begin{equation*}
    \bfu^0(x,x_f) \!:= \!(u^0(0;x,x_f),u^0(1;x,x_f),\!\dots\!,u^0(N\!-\!1;x,x_f)).
\end{equation*}
The corresponding optimal predicted trajectory is denoted as
\begin{equation*}
    \mathbf x^0(x,x_f) \!:= \!(x^0(0;x,x_f),x^0(1;x,x_f),\!\dots\!,x^0(N;x,x_f)).
\end{equation*}
Given this optimal solution, only the first input is applied to the system at each time step. We define the PG-MPC control policy $\kappa:\bbX\times\bbX\rightarrow\bbU$ as $\kappa(x,x_f) = u^0(0;x,x_f)$.

\begin{figure}
    \centering
    \includegraphics[width=0.48\textwidth]{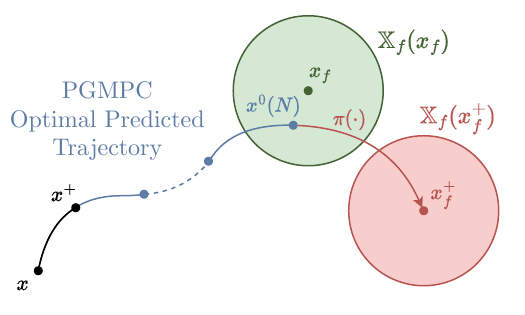}
    \caption{Illustration of the closed-loop dynamics of the pair $(x,x_f)$ for Policy-Guided MPC. For the first time step, the initial central point $x_f$ is defined as the state obtained by rolling out the policy $\pi(\cdot)$ from the initial state $x$ for $N$ steps. The next state $x^+$ is obtained by applying the first input of the optimal input trajectory, while the next central point $x_f^+$ is obtained by rolling out for one step the policy $\pi(\cdot)$ from the last predicted state of the optimal trajectory. This is repeated for all subsequent time steps.}
    \label{fig:cl_dia}
\end{figure}

At each time step, we update $x_f$ by rolling out (simulating) the policy $\pi(\cdot)$ from the last state of the optimal predicted trajectory, as shown in \cref{fig:cl_dia}. Note that this update uses the terminal state of optimal trajectory $x^0(N;x,x_f)$, rather than the current central point $x_f$.
Thus, we have the following closed-loop dynamics for the pair $(x,x_f)$:
\begin{equation}
    \begin{aligned}
        x^+ = h_1(x,x_f) := f(&x,u^0(0;x,x_f)) \\
        x_f^+ = h_2(x,x_f) := f(&x^0(N;x,x_f),\pi(x^0(N;x,x_f)))
    \end{aligned}
\end{equation}

For the first time step, however, the initial central point $x_f(0)$ is defined as the state obtained by rolling out the policy $\pi(\cdot)$ from the initial state $x(0)$ for $N$ steps, i.e. $x_f(0) = \phi_{\pi}(N;x(0))$.

\section{Performance guarantees}\label{sec:performance_guarantees}
To streamline notation, we define the extended state $z:=(x,x_f)\in\calZ_N$ and the dynamics of $z$ are given by
\begin{equation}\label{eq:cl_sys_z}
    z^+ = (x^+,x_f^+) = h(z) := (h_1(x,x_f),h_2(x,x_f))
\end{equation}

We now consider the closed-loop extended state from the initial state $x\in\bbX$.
Given the initial state $x\in\bbX$ and the dynamics in \cref{eq:cl_sys_z}, let $\psi_\kappa(k;x)$ denote the closed-loop extended state at time $k$, i.e., $\psi_\kappa(\cdot)$ satisfies
\begin{align*}
    &\psi_\kappa(0;x) =(x,\phi_{\pi}(N;x)) \\
    &\psi_\kappa(k+1;x) = h(\psi_\kappa(k;x)) \qquad \forall k\in\bbI{0}{\infty}
\end{align*}
Thus, we have the closed-loop state at time $k$, denoted as $\phi_{\kappa}(k;x)$ and defined such that $(\phi_{\kappa}(k;x),\,\cdot\,) = \psi_\kappa(k;x)$.

The realized stage cost along the nominal PG-MPC closed-loop trajectory is denoted by $\ell_\kappa(k;x):=\ell\bigl(\phi_\kappa(k;x),\kappa(\psi_\kappa(k;x))\bigr)$.
This sequence uses the prescribed initialization
$x_f(0)=\phi_\pi(N;x)$ embedded in the definition of $\psi_\kappa(0;x)$.

To analyze the closed-loop properties of PG-MPC, we frequently make use of the following candidate solution for the optimization problem in \cref{eq:pgmpc}: 
For any $z\in\calZ_N$, we denote the candidate solution for $z^+$ as $\tilde{\bfu}^+ = \zeta(z)$, where
\begin{equation}\label{eq:warm_start}
    \begin{aligned}
        \zeta(z) := \Big(u^0(1;z),\dots,u^0(N-&1;z), \pi\big(x^0(N;z)\big)\Big)
    \end{aligned}
\end{equation}

To guarantee that the MPC optimization problem remains feasible, we next establish that $\calZ_N$ is positively invariant.

\begin{definition}[Positive invariance]
    The set $\calZ$ is positive invariant for the system $z^+=h(z)$ if $h(z)\in\calZ$ for all $z\in\calZ$.
\end{definition}
\vspace{0.3em}

\begin{lemma}\label{lem:posinv_and_welldef}
    If \cref{as:cont_f_ell_closed_compact,as:terminal_cost_and_region,as:policy_constr_satisf_and_finite} hold, then for each $z\in\calZ_N$ a solution to the optimization problem in \cref{eq:pgmpc} exists, the set $\calZ_N$ is positive invariant for the system in \cref{eq:cl_sys_z}, and the closed-loop (extended) state trajectories $\psi_\kappa(k;x)$ are well defined for all $x\in\bbX$ and $k\in\bbI{0}{\infty}$.
\end{lemma}

\begin{proof}
From continuity/regularity conditions in \cref{as:terminal_cost_and_region,as:cont_f_ell_closed_compact}, we satisfy the standard requirements to ensure that a solution to the MPC optimization problem in \cref{eq:pgmpc} exists for all $z\in\calZ_N$ \cite[Prop. 2.4]{rawlingsModelPredictiveControl2017}. 

Choose any $z\in\calZ_N$. 
For $z^+=h(z)$, we consider the candidate solution $\tilde{\bfu}^+ = \zeta(z)$, defined in \cref{eq:warm_start}.
Clearly, $\tilde{\bfu}^+\in\bbU^N$. 
Since the inputs $(u^0(1;z),\dots,u^0(N-1;z))$ were feasible for $z$, the intermediate predicted states satisfy:
\begin{equation*}
    \hat{\phi}(k;x^+,\tilde{\bfu}^+) = \hat{\phi}(k+1;x,\bfu^0(z)) \in\bbX \quad \forall k\in\bbI{1}{N-1}.
\end{equation*}
Since the first $N-1$ inputs are the same, we have that
\begin{equation*}
    x^0(N;z) = \hat{\phi}(N;x,\bfu^0(z)) = \hat{\phi}(N-1;x^+,\tilde{\bfu}^+)
\end{equation*}
and therefore
\begin{equation*}
    \hat{\phi}(N;x^+,\tilde{\bfu}^+) = f(x^0(N;z),\pi(x^0(N;z))) = x_f^+\in\bbX_f(x_f^+).
\end{equation*}
Furthermore, $x_f^+\in\bbX$ since the policy satisfies the state constraints by \cref{as:policy_constr_satisf_and_finite}.
Thus, we have that $\tilde{\bfu}^+\in\calU_N(z^+)$ and therefore $z^+\in\calZ_N$. 
Since the choice of $z\in\calZ_N$ was arbitrary, we have that $\calZ_N$ is positive invariant. 

Choose any initial $x\in\bbX$. For the initial terminal center $x_f=\phi_{\pi}(N;x)$, we consider input trajectory generated by the policy rollout: $\tilde{\bfu} = (\pi(\phi_{\pi}(0;x)),\dots, \pi(\phi_{\pi}(N-1;x)))$, which satisfies $\tilde{\bfu}\in\bbU^N$ and $\phi_{\pi}(0;x)\in\bbX$ by \cref{as:policy_constr_satisf_and_finite}. By definition, $\hat{\phi}(N;x,\tilde{\bfu})=\phi_{\pi}(N;x)=x_f\in\bbX_f(x_f)$. 
Thus, $\tilde{\bfu}\in\calU_N(x,x_f)$ and $z=(x,x_f)\in\calZ_N$. 
Therefore, $\psi_\kappa(0;x)\in\calZ_N$ and, since $\calZ_N$ is positive invariant, PG-MPC remains feasible and $\psi_\kappa(k;x)$ is well defined $\forall k\geq0$.
\end{proof}

\subsection{One-step cost inequality}\label{subsec:cost_decrease_ineq}
To simplify the subsequent analysis, we introduce the shifted cost $\bar{V}_N:\bbX\times\bbX\times\bbU^N\rightarrow\bbR$ defined as
\begin{equation}\label{eq:shifted_cost}
    \bar{V}_N(x,x_f,\bfu) := V_N(x,x_f,\bfu) + \gamma^N J_{\pi}(x_f).
\end{equation}
Since $J_{\pi}(x_f)$ does not depend on $\bfu$, the minimizer $\bfu^0(x,x_f)$ is unchanged, and the optimal shifted cost is
\begin{equation}\label{eq:shifted_cost_opt}
    \bar{V}_N^0(x,x_f) := V_N^0(x,x_f) + \gamma^N J_{\pi}(x_f).
\end{equation}

For the shifted cost, we establish the following one-step inequality.
\begin{lemma}[One-step cost inequality]\label{lem:cost_dec}
    If \cref{as:cont_f_ell_closed_compact,as:policy_constr_satisf_and_finite,as:terminal_cost_and_region} hold, then we have that
    \begin{equation}\label{eq:cost_decrease}
        \gamma\bar{V}_N^0(x^+,x_f^+) \leq  \bar{V}_N^0(x,x_f) - \ell(x,{\kappa}(x,x_f))
    \end{equation}
    for all $(x,x_f)\in\calZ_N$.
\end{lemma}

\begin{proof} 
    For any $(x,x_f)\in\mathcal{Z}_N$, we denote the warm-start $\tilde{\mathbf{u}}^+$ for $(x^+,x_f^+)$ as in \cref{eq:warm_start}.
    We therefore have that
    \begin{equation}\label{eq:V0_decrease}
        \begin{aligned}
            \gamma V&_N(x^+,x_f^+,\tilde{\mathbf{u}}^+) - V_N^0(x,x_f) = \\
            &-\ell(x,u^0(0;x,x_f)) \\
            &+\gamma^N\ell(x^0(N;x,x_f),\pi(x^0(N;x,x_f)))\\ 
            &-\gamma^NV_f(x^0(N;x,x_f),x_f) 
        \end{aligned}
    \end{equation}
    where $f(x^0(N;x,x_f),\pi(x^0(N;x,x_f))) = x_f^+$ and thus
    \begin{equation*}
        \begin{aligned}
            V_f(f(x^0(N;x,x_f),\pi(x^0(N;x,x_f))),&x_f^+) = 0
        \end{aligned}
    \end{equation*}
    since $V_f(x_f,x_f)=0$ for all $x_f\in\bbX$ by \cref{as:terminal_cost_and_region}.\\
    
    From \cref{as:terminal_cost_and_region}, we have
    \begin{equation}\label{eq:assumption3_x0N}
        V_f(x^0(N;x,x_f),x_f) \geq J_\pi(x^0(N;x,x_f)) - J_\pi(x_f).
    \end{equation}
 	Since $J_{\pi}(x)$ satisfies the Bellman equation we have
    \begin{equation}\label{eq:bellman_x0N}
        \begin{aligned}
            J_{\pi}(x^0(N;x,x_f))=\,&\ell(x^0(N;x,x_f),\pi(x^0(N;x,x_f))) \\
            &+\gamma J_{\pi}(x_f^+).
        \end{aligned}
    \end{equation}
    Combining \cref{eq:assumption3_x0N,eq:bellman_x0N}, we obtain
    \begin{equation*}
        \begin{aligned}
            \gamma J_{\pi}(x_f^+) - J_{\pi}(x_f) \leq &-\ell(x^0(N;x,x_f),\pi(x^0(N;x,x_f))) \\
            & +V_f(x^0(N;x,x_f),x_f).
        \end{aligned}
    \end{equation*}
    Multiplying the above inequality by $\gamma^N$, adding it to the cost difference identity in \eqref{eq:V0_decrease}, and applying the definition of the shifted cost in \cref{eq:shifted_cost,eq:shifted_cost_opt}, we obtain
    \begin{equation}\label{eq:cost_decrease_candidate}
        \gamma \bar{V}_N(x^+, x_f^+, \tilde{\mathbf{u}}^+) - \bar{V}_N^0(x,x_f) \leq - \ell(x,\kappa(x,x_f)).
    \end{equation}
    Finally, since $\tilde{\mathbf{u}}^+\in\calU_N(x^+,x_f^+)$, we have $\bar V_N^0(x^+,x_f^+)\leq\bar V_N(x^+,x_f^+,\tilde{\mathbf{u}}^+)$, and we obtain \cref{eq:V0_decrease}.
\end{proof}


\begin{lemma}[Lower bound on the shifted cost]\label{lem:Vbar_lower_bound}
    If \cref{as:cont_f_ell_closed_compact,as:policy_constr_satisf_and_finite,as:terminal_cost_and_region} hold, then there exists $b_N\in\bbR$ such that
    \begin{equation}\label{eq:barVN0_lower_bound}
        \bar{V}_N^0(x,x_f) \geq b_N \qquad \forall (x,x_f)\in\calZ_N.
    \end{equation}
\end{lemma}
\begin{proof}
    For any $z=(x,x_f)\in\calZ_N$, the optimal terminal state satisfies $x^0(N;z)\in\bbX_f(x_f)$, so that, by \cref{eq:terminal_cost_and_region_lower_bound},
    \begin{equation*}
        V_f(x^0(N;z),x_f) + J_\pi(x_f) \geq J_\pi(x^0(N;z)) \geq b_\pi,
    \end{equation*}
    while each of the $N$ stage costs is lower bounded by $\ell_{\min}$ by \cref{as:cont_f_ell_closed_compact}. The claim then follows from the definition in \cref{eq:shifted_cost_opt} and $b_N := \sum_{k=0}^{N-1}\gamma^k\ell_{\min} + \gamma^N b_\pi$. 
\end{proof}

\subsection{Nominal performance bounds}
We now establish nominal performance bounds for the closed-loop system under the PG-MPC scheme. 
These results quantify how the long-term cost of the resulting PG-MPC control law ${\kappa}(\cdot)$ compares to that of the guiding policy $\pi(\cdot)$. 
In particular, we show that the cumulative cost of PG-MPC remains lower than the cost achieved by the guiding policy, up to an additional term that is negligible to the asymptotic bounds and disappears entirely for nonnegative stage costs.

\begin{theorem}[Transient performance bound]\label{thm:perf_bound}
    If \cref{as:cont_f_ell_closed_compact,as:policy_constr_satisf_and_finite,as:terminal_cost_and_region} hold, then for any $T\geq1$ and initial $x\in\bbX$, we have
    \begin{equation}\label{eq:perf_bound}
        \sum_{k=0}^{T-1}\gamma^k\ell_\kappa(k;x) + \gamma^T\bar{V}_N^0(\psi_\kappa(T;x)) \leq J_{\pi}(x).
    \end{equation}
\end{theorem}
\vspace{0.3cm}

\begin{proof}
    Consider any initial state $x\in\mathbb{X}$ and $x_f=\phi_\pi(N;x)$. From \cref{lem:posinv_and_welldef}, we have that $\psi_\kappa(k;x)\in\mathcal{Z}_N$ for $k\in\bbI{0}{\infty}$.
    Repeated application of \cref{eq:cost_decrease} along the closed-loop trajectory from $k=0$ to $T-1$ gives:
    \begin{equation*}
            \sum_{k=0}^{T-1}\gamma^k\ell_\kappa(k;x) + \gamma^{T}\bar{V}_N^0(\psi_\kappa(T;x)) \leq \bar{V}_N^0(\psi_\kappa(0;x))
    \end{equation*}
    From $x_f=\phi_\pi(N;x)$ and the definition of $J_{\pi}(\cdot)$, we have
    \begin{equation*}
            \bar{V}_N^0(\psi_\kappa(0;x)) \leq
            \sum_{k=0}^{N-1}\gamma^k\ell_\pi(k;x) + \gamma^N J_{\pi}(\phi_\pi(N;x)) = J_{\pi}(x)
    \end{equation*}
    and \cref{eq:perf_bound} follows by combining these inequalities. 
\end{proof}

\Cref{thm:perf_bound} shows that, at any timestep T, the closed-loop cost accumulated under PG-MPC is upper bounded by the cost $J_\pi(x)$ of the guiding policy, up to the residual term $\gamma^T\bar{V}_N^0(\psi_\kappa(T;x))$, which represents PG-MPC's own estimate of the remaining cost.
This residual term can be dropped whenever the stage cost is nonnegative, as the next corollary shows.

\begin{corollary}[Transient performance bound with $\ell(\cdot)\geq0$]\label{cor:correction_free}
    If \cref{as:cont_f_ell_closed_compact,as:policy_constr_satisf_and_finite,as:terminal_cost_and_region} hold and the stage cost is nonnegative ($\ell_{\min}\geq 0$), 
    then for any $T\geq1$ and initial $x\in\bbX$, we have
    \begin{equation}\label{eq:correction_free_bound}
        \sum_{k=0}^{T-1}\gamma^k\ell_\kappa(k;x)\leq J_\pi(x).
    \end{equation}
\end{corollary}
\vspace{0.3cm}
\begin{proof}
    Since $\ell(\cdot)$ is nonnegative, $J_\pi(x)\geq b_{\pi}:=0$ for all $x\in\bbX$. Thus, $b_N=0$ in \cref{lem:Vbar_lower_bound} and $\gamma^T\bar{V}_N^0(\psi_\kappa(T;x))\geq 0$ can be dropped from \cref{eq:perf_bound}, yielding \cref{eq:correction_free_bound}.
\end{proof}

For sign-indefinite stage costs, however, the residual term $\gamma^T\bar{V}_N^0(\psi_\kappa(T;x))$ cannot be dropped, since the closed loop may temporarily exceed $J_\pi(x)$ while incurring transient cost to reach regions of negative stage cost.
Asymptotically, as $T\to\infty$, this lower bound vanishes for $\gamma<1$ and is negligible  for $\gamma=1$ in average cost. 

\begin{theorem}[Asymptotic performance bounds]
    If \cref{as:cont_f_ell_closed_compact,as:policy_constr_satisf_and_finite,as:terminal_cost_and_region} hold, then for any $\gamma\in(0,1)$, we have
    \begin{equation}\label{eq:asy_perf_bound_1}
        \limsup_{T\rightarrow\infty} \sum_{k=0}^{T-1} \gamma^k 
        \Big(\ell_\kappa(k;x) \, -\ell_\pi(k;x)\Big) \leq 0
    \end{equation}
    for all $x\in\bbX$. Moreover, for $\gamma=1$, we have
    \begin{equation}\label{eq:asy_perf_bound_2}
        \limsup_{T\rightarrow\infty} 
        \frac{1}{T}\sum_{k=0}^{T-1}
        \Big(\ell_\kappa(k;x) -\ell_\pi(k;x)\Big) \leq 0
    \end{equation}
    for all $x\in\bbX$. 
\end{theorem}

\vspace{0.2cm}
\begin{proof}
    Consider any $x\in\bbX$ and any $T\geq1$.
    By definition of $J_\pi(\cdot)$, we have that
    \begin{equation}\label{eq:Jpi_split}
            J_{\pi}(x) = \sum_{k=0}^{T-1}\gamma^k\ell_\pi(k;x) + \gamma^T J_{\pi}(\phi_\pi(T;x)).
    \end{equation}
    Substituting \cref{eq:Jpi_split} into the performance bound in \cref{eq:perf_bound} gives
    \begin{equation}\label{eq:perf_bound_diff}
        \small
        \begin{aligned}
            \sum_{k=0}^{T-1}\gamma^k\Bigl(\ell_\kappa(k;x)& - \ell_\pi(k;x)\Bigr) \\
            &\leq \gamma^T \bigl(J_{\pi}(\phi_\pi(T;x)) - \bar{V}_N^0(\psi_\kappa(T;x))\bigr).
        \end{aligned}
    \end{equation}
    By \cref{lem:Vbar_lower_bound}, $\bar{V}_N^0(\psi_\kappa(T;x))\geq b_N$, so the right-hand side of \cref{eq:perf_bound_diff} is bounded above and we get:
    \begin{equation}\label{eq:perf_bound_diff_lower_bound}
        \small
        \begin{aligned}
            \sum_{k=0}^{T-1}\gamma^k\Bigl(\ell_\kappa(k;x)& - \ell_\pi(k;x)\Bigr) \\
            &\leq \gamma^T J_{\pi}(\phi_\pi(T;x)) - \gamma^T b_N.
        \end{aligned}
    \end{equation}
    \\
    We will now consider two cases: $\gamma\in(0,1)$ and $\gamma=1$.

	The term $\gamma^T J_{\pi}(\phi_\pi(T;x))$ satisfies
    \begin{equation*}
        \gamma^T J_{\pi}(\phi_\pi(T;x)) = \sum_{k=T}^{\infty}\gamma^k\ell_\pi(k;x),
    \end{equation*}
    i.e., it is the $T$-th tail of the series defining $J_\pi(x)$.
    Thus, $\gamma^T J_{\pi}(\phi_\pi(T;x))$ vanishes as $T\rightarrow\infty$ because $J_\pi(x)$ is convergent by \cref{as:policy_constr_satisf_and_finite} and the tail of a convergent series vanishes in the limit.
    The remaining term $\gamma^T b_N$ also vanishes as $T\rightarrow\infty$, so the right-hand side of \cref{eq:perf_bound_diff_lower_bound} vanishes in the limit, yielding \cref{eq:asy_perf_bound_1}.

    For $\gamma=1$, equation \cref{eq:perf_bound_diff_lower_bound} reads:
    \begin{equation*}
        \small
        \sum_{k=0}^{T-1}\Bigl(\ell_\kappa(k;x) - \ell_\pi(k;x)\Bigr) \leq J_{\pi}(\phi_\pi(T;x)) - b_N.
    \end{equation*}
    As in the case $\gamma\in(0,1)$, the term $J_{\pi}(\phi_\pi(T;x))$ vanishes as $T\rightarrow\infty$.
    Dividing both sides by $T$ and taking the limit as $T\rightarrow\infty$ gives \cref{eq:asy_perf_bound_2}.
\end{proof}

\section{Asymptotic stability}\label{sec:stability}

In this subsection, we analyze the stability properties of PG-MPC for the undiscounted case ($\gamma=1$) under the assumption that the guiding policy $\pi(\cdot)$ is convergent to the origin.

\begin{definition}[{Asymptotic stability \cite[Def.~2.11]{rawlingsModelPredictiveControl2017}}]
    Suppose $\mathbb{S}$ is a positive invariant set for the system $z^+=h(z)$ and contains the origin. The origin is asymptotically stable for $z^+=h(z)$ in $\mathbb{S}$ if there exists a function $\beta\in\calK\mathcal{L}$ such that, for every $z(0)\in\mathbb{S}$, the corresponding solution satisfies
    \begin{equation*}
        |z(k)| \leq \beta(|z(0)|,k) \quad \forall k\in\bbI{0}{\infty}.
    \end{equation*}
\end{definition}
\vspace{0.3em}

\begin{definition}[{Lyapunov function \cite[Def.~2.12]{rawlingsModelPredictiveControl2017}}]\label{def:lyapunov_function}
    Suppose $\mathbb S$ is a positive invariant set for the system $z^+=h(z)$ and contains the origin.
    A function $V:\mathbb S\rightarrow\bbR_{\geq0}$ is a Lyapunov function for $z^+=h(z)$ on $\mathbb S$ if there exist $\alpha_1,\alpha_2\in\calK_\infty$ and a continuous, positive definite function $\alpha_3$ such that
    \begin{equation*}
        \begin{aligned}
            \alpha_1(|z|) &\leq V(z) \leq \alpha_2(|z|),\\
            V(h(z)) &\leq V(z)-\alpha_3(|z|),
        \end{aligned}
        \qquad \forall z\in\mathbb S.
    \end{equation*}
\end{definition}
\vspace{0.3em}

By the discrete-time Lyapunov theorem \cite[Thm.~2.13]{rawlingsModelPredictiveControl2017}, existence of a Lyapunov function implies asymptotic stability of the origin in $\mathbb S$.
We seek to construct a Lyapunov function for the PG-MPC extended state $z=(x,x_f)$.
To this end, we require additional structure on the stage cost $\ell(\cdot)$, the terminal cost $V_f(\cdot)$, and the value function $J_\pi(\cdot)$ of the guiding policy, which we introduce one at a time.

The first, standard assumption is positive definiteness of the stage cost, establishing the origin as the target equilibrium.
\begin{assumption}[Stage cost and origin]\label{as:positive_definite_cost}
    There exists a function $\alpha_\ell \in \calK_\infty$ such that $\ell(x,u) \geq \alpha_\ell(|x|) \ \forall (x,u)\in\bbX\times\bbU$.
    Moreover, the origin is a zero cost fixed point for policy $\pi(\cdot)$, i.e. $\ell(0,\pi(0)) = 0$ and $f(0,\pi(0)) = 0$.
\end{assumption}

The following assumption relates the terminal cost $V_f(\cdot)$, the cost-to-go $J_\pi(\cdot)$, and the stage cost $\ell(\cdot)$ over the terminal region, and is used to establish both the descent property and the upper bound.
\begin{assumption}\label{as:three_stability_assumptions}
    The terminal region $\bbX_f(x_f)$ is a compact subset of $\bbX$ that contains $x_f$.
    The terminal cost $V_f:\bbX\times\bbX\rightarrow\bbR$ is continuous and
    there exist $\sigma_1 \in \calK_\infty$ and $c_1 > 0$ such that 
    \begin{subequations}
    \begin{align}%
        & J_\pi(x) - J_\pi(x_f) \leq \sigma_1(|x-x_f|) \label{eq:cost_to_go_continuity}\\
        & V_f(x,x_f) \geq J_\pi(x) - J_\pi(x_f) + c_1 \sigma_1(|x-x_f|) \label{eq:terminal_cost_and_region_lower_bound_stability}%
        \end{align}
    \end{subequations}
    for all $x\in\bbX_f(x_f), x_f\in\bbX$.
\end{assumption}

The first inequality requires a (local) $\calK$-function upper bound $\sigma_1(\cdot)$ on the marginal increase in the cost-to-go $J_\pi(x)$ as the state $x$ deviates from the terminal region center $x_f$, which must hold uniformly for all $x_f\in\bbX$. By itself, this bound is not restrictive and satisfied by any uniformly continuous cost-to-go $J_\pi(\cdot)$.
The second inequality strengthens \cref{eq:terminal_cost_and_region_lower_bound} of \cref{as:terminal_cost_and_region} by the margin $c_1\sigma_1(|x-x_f|)$: in addition to dominating the relative cost-to-go, the terminal cost must include an additional penalty on the distance between $x$ and $x_f$ that is proportional to the upper bound from first inequality. This requirement is slightly more restrictive than \cref{as:terminal_cost_and_region}, but the assumption is still primarily a design requirement and straightforward to satisfy in many cases. For example, if $J_\pi(\cdot)$ is Lipschitz continuous, then any terminal cost satisfying \cref{as:terminal_cost_and_region} can be modified to satisfy \cref{as:three_stability_assumptions} by including an additional penalty term $\rho |x-x_f|$ with \textit{any} $\rho>0$. 


The remaining two assumptions are needed only to establish the upper bound.
Bounding $V(z)$ from above requires that the terminal cost is also upper bounded (within the terminal set). 
\begin{assumption}\label{as:upper_bound_Vf}
    There exists $\sigma_2 \in \calK_\infty$ such that
    \begin{equation*}
        V_f(x,x_f) \leq J_\pi(x) - J_\pi(x_f) + \sigma_2(|x-x_f|)
    \end{equation*}
    for all $x_f\in\bbX$ and $x\in\bbX_f(x_f)$.
\end{assumption}
In combination, \cref{as:three_stability_assumptions,as:upper_bound_Vf} sandwich the terminal cost around the relative cost-to-go: the difference must lie between $c_1\sigma_1(|x-x_f|)$ and $\sigma_2(|x-x_f|)$, recovering the zero-cost condition $V_f(x_f,x_f)=0$. For example, if $\bbX$ is compact, continuity of $V_f$ and $J_\pi$, together with $V_f(x_f,x_f)=0$, suffices to construct such a function $\sigma_2\in\calK_\infty$ \cite[Prop.~B.25]{rawlingsModelPredictiveControl2017}.  


The upper bound is built from a feasible trajectory that must exist for every state near the origin. 
For this trajectory to remain admissible as the terminal region center $x_f$ varies, the possible terminal sets must share a common neighborhood of the origin.
\begin{assumption}\label{as:nonempty_intersection}
    There exists $\varepsilon_c > 0$ such that the set
    \begin{equation*}
        \mathcal I_c := \bigcap_{x_f\in\mathbb{B}_{\varepsilon_c}} \bbX_f(x_f)
    \end{equation*}
    contains the origin in its interior and $\mathcal{I}_c\subseteq \bbX$. 
    Moreover, we assume $\pi(\cdot)$ to be continuous on this set.
\end{assumption}

This condition is mild: it holds by construction whenever each terminal set contains a ball of fixed radius around its center, as in the constructions of \cref{sec:constructing_terminal_ingredients}. Note that we only require continuity of the policy $\pi(\cdot)$ on this set near the origin, and not necessarily in all of $\bbX$. 

\begin{assumption}[Local boundedness of the policy cost]\label{as:Jpi_locally_bounded}
    For every $r>0$, there exists $M_r<\infty$ such that $J_\pi(x)\leq M_r \ \forall x\in\bbX$ with $|x|\leq r$.
\end{assumption}

\Cref{as:Jpi_locally_bounded} is used only to extend the Lyapunov upper bound from a neighborhood of the origin (local stability) to all of $\calZ_N$ (global stability).

%

The following theorem establishes asymptotic stability of the origin for the closed loop system under PG-MPC.
\begin{theorem}[Asymptotic Stability]\label{thm:stability}
    Suppose \cref{as:cont_f_ell_closed_compact,as:policy_constr_satisf_and_finite,as:terminal_cost_and_region,as:positive_definite_cost,as:three_stability_assumptions,as:upper_bound_Vf,as:nonempty_intersection,as:Jpi_locally_bounded} hold with $\gamma=1$.
    Then the function $V$ defined in \cref{eq:lyapunov_candidate} is a Lyapunov function for the closed-loop system \cref{eq:cl_sys_z} on $\calZ_N$.
    Consequently, the origin is asymptotically stable in $\calZ_N$.
\end{theorem}

\begin{proof}
    We verify the three conditions in \cref{def:lyapunov_function} separately for the Lyapunov function:
    \begin{equation}\label{eq:lyapunov_candidate}
    	V(x,x_f) := \bar{V}_N^0(x,x_f) + c_3J_\pi(x_f),
    \end{equation}
    in which $c_3=c_1/(c_1+1)$ with $c_1>0$ from \cref{as:three_stability_assumptions}.

    \textit{\textbf{1) Descent condition:}}
    For any $z=(x,x_f)\in\calZ_N$, we denote the candidate solution for $z^+$ as $\tilde{\bfu}^+=\zeta(z)$, defined in \cref{eq:warm_start}. Applying the same approach as the Proof of \cref{lem:cost_dec}, but with the stronger bound in \cref{eq:terminal_cost_and_region_lower_bound_stability} instead of \cref{eq:terminal_cost_and_region_lower_bound}, we have
    \begin{equation}\label{eq:cost_decrease_Vbaroptimal}
        \begin{aligned}
            \bar{V}_N^0(x^+, x_f^+) - &\bar{V}_N^0(x, x_f) \leq  \\
            &-\alpha_\ell(|x|) - c_1\sigma_1(|x^0(N;x,x_f)-x_f|).
        \end{aligned}
    \end{equation}
    We now consider the behavior of $x_f$ along the closed-loop trajectory using $J_\pi(x_f)$.
    From the Bellman equation for $J_\pi(\cdot)$, we have that
    \begin{equation}\label{eq:Bellman_xfplus_x0N}
        \begin{aligned}
            J_\pi(x_f^+) =\, &J_\pi(x^0(N;x,x_f)) \\
            &  - \ell(x^0(N;x,x_f),\pi(x^0(N;x,x_f))).
        \end{aligned}
    \end{equation}
    Since $\alpha_\ell(\cdot)\in\calK_{\infty}$ and $\sigma_1(\cdot)\in\calK_{\infty}$ from \cref{as:positive_definite_cost,as:three_stability_assumptions}, we can define $\tilde{\alpha}_{\ell}(s) := \min\{\alpha_\ell(s),c_1\sigma_1(s)\}$, which is also a $\calK_{\infty}$ function. 
    For any $x_f\in\bbX$ and $x\in\bbX$, the triangle inequality gives $\frac{|x_f|}{2}\leq\max\{|x|,|x-x_f|\}$.
    and therefore
    \begin{equation*}
        \begin{aligned}
            \tilde{\alpha}_\ell(|x_f|/2) 
            & \leq \tilde{\alpha}_\ell(|x|/2 + |x-x_f|/2) \\
            &\leq \tilde{\alpha}_\ell(|x|)+\tilde{\alpha}_\ell(|x-x_f|)\\
            &\leq \alpha_\ell(|x|)+c_1\sigma_1(|x-x_f|)\\
            &\leq \ell(x,u)+c_1\sigma_1(|x-x_f|).
        \end{aligned}
    \end{equation*}
    Equivalently, for every $x_f\in\bbX$ and $(x,u)\in\bbX\times\bbU$ we have that $-\ell(x,u) \leq -\tilde{\alpha}_\ell(|x_f|/2) + c_1\sigma_1(|x-x_f|)$.
    Evaluating this bound at $(x^0(N;x,x_f),\pi(x^0(N;x,x_f)))$ and applying it to \cref{eq:Bellman_xfplus_x0N} gives
    \begin{equation*}
        \begin{aligned}
            J_\pi(x_f^+) \leq{}& J_\pi(x^0(N;x,x_f)) - \tilde{\alpha}_\ell(|x_f|/2)\\
            &+ c_1\sigma_1(|x^0(N;x,x_f)-x_f|).
        \end{aligned}
    \end{equation*}
    Using the upper bound on $J_\pi(\cdot)$ from \cref{as:three_stability_assumptions}, we have 
    \begin{equation}\label{eq:cost_decrease_Jpi}
        \begin{aligned}
            J_\pi(x_f^+) \leq\, &J_\pi(x_f) - \tilde{\alpha}_\ell(|x_f|/2) \\
            &+ (c_1+1)\sigma_1(|x^0(N;x,x_f)-x_f|).
        \end{aligned}
    \end{equation}
    Combining the inequalities in \cref{eq:cost_decrease_Vbaroptimal,eq:cost_decrease_Jpi} with the definition of $V$ in \cref{eq:lyapunov_candidate}, we have
    \begin{equation*}
        \begin{aligned}
            V(x^+,x_f^+) \leq\, V(x,x_f) - \alpha_\ell(|x|) - c_3\tilde{\alpha}_\ell(|x_f|/2).
        \end{aligned}
    \end{equation*}
    From the definition of $\tilde{\alpha}_\ell(\cdot)$ and $c_3=c_1/(c_1+1)\in(0,1)$, we have
    \begin{equation*}
    	\alpha_\ell(|x|) + c_3\tilde{\alpha}_\ell(|x_f|/2) \geq c_3\tilde{\alpha}_\ell(|x|)+c_3\tilde{\alpha}_\ell(|x_f|/2).
    \end{equation*}
    Moreover, because $\tilde{\alpha}_{\ell}\in\calK_{\infty}$, we have
    \begin{equation*}
    	\tilde{\alpha}_\ell(|x|)+\tilde{\alpha}_\ell(|x_f|/2) \geq \tilde{\alpha}_\ell\left(\frac{|x|+|x_f|}{4}\right) \geq \tilde{\alpha}_\ell\left(\frac{|z|}{4}\right)
    \end{equation*}
	which holds because of the triangle inequality $|z|\leq |x| + |x_f|$. 
%
%
    Defining $\alpha_3(s) := c_3\tilde{\alpha}_\ell(s/4)$, we have that $\alpha_3\in\calK_\infty$ and that the cost decreases as $V(z^+) \leq V(z) - \alpha_3(|z|) \quad \forall z\in\calZ_N$.

    \textit{\textbf{2) Lower comparison bound:}}
    The optimal shifted cost $\bar V^0_N(x,x_f) $ is bounded below by zero since the stage costs are nonnegative and, by the lower bound on $V_f(\cdot)$ in \cref{as:three_stability_assumptions}, $V_f(x^0(N;x,x_f),x_f) + J_\pi(x_f) \geq 0$.
    We can then conclude that the candidate Lyapunov function is also bounded below by zero.
    From the cost decrease property established above, we have that $0 \leq V(z^+) \leq V(z) - \alpha_3(|z|)$ and thus $V(z) \geq \alpha_1(|z|)$ for all $z\in\calZ_N$,
    in which $\alpha_1(s) := \alpha_3(s)$ is a $\calK_\infty$ function.

    \textit{\textbf{3) Upper comparison bound:}}
    Since the origin lies in the interior of $\mathcal I_c$ by \cref{as:nonempty_intersection}, choose 
    $\zeta>0$ sufficiently small that $\chi := \{x\in\bbX\,|\,J_\pi(x)\leq\zeta\} \subseteq\mathcal I_c$.
    Such a choice exists because $J_\pi(x)\geq\alpha_\ell(|x|)$ and $\alpha_{\ell}\in\calK_{\infty}$. Moreover, $\chi$ contains a neighborhood of the origin: from \cref{eq:cost_to_go_continuity} with $x_f=0$, we have $ J_\pi(x)\leq \sigma_1(|x|)$ with $\sigma_1(\cdot)\in\calK_{\infty}$ for all $x\in \mathcal{I}_c$, and therefore $\mathbb{B}_{r} \subseteq \chi$ with $r:=\sigma_1^{-1}(\zeta)$. 
    
    
    From the Bellman equation, we have that starting from any $x\in\chi$, the cost decreases along the trajectory generated by the guiding policy $\pi(\cdot)$ is $J_\pi(\phi_\pi(k+1;x)) = J_\pi(\phi_\pi(k;x)) - \ell_\pi(k;x)$ for $k\in\bbI{0}{\infty}$.
    Since $\ell_\pi(k;x)\geq 0$, we have that $J_\pi(\phi_\pi(k;x))\leq J_\pi(x)\leq \zeta$ for all $k\in\bbI{0}{\infty}$ and therefore $\phi_\pi(k;x)\in\chi$ for $k\in\bbI{0}{\infty}$.
    In particular, $\phi_\pi(N;x)\in\chi\subseteq\bbX_f(x_f)$ for all $x_f\in\mathbb{B}_{\varepsilon_c}$, so the terminal constraint of PG-MPC is satisfied and \cref{as:upper_bound_Vf} applies at $\phi_\pi(N;x)$. 
    
    A rollout of policy $\pi(\cdot)$ for $N$ steps from any $x\in\chi$ therefore provides a feasible trajectory for PG-MPC, such that
    \begin{equation*}
            \bar V_N^0(x,x_f) \leq \sum_{k=0}^{N-1}\ell_\pi(k;x) + V_f(\phi_\pi(N;x),x_f) + J_\pi(x_f).
    \end{equation*}
    The upper bound for $V_f(\cdot)$ from \cref{as:upper_bound_Vf} gives
    \begin{equation*}
        \begin{aligned}
            \bar V_N^0(x,x_f) \leq& \sum_{k=0}^{N-1}\ell_\pi(k;x) + J_\pi(\phi_\pi(N;x)) \\
            &+ \sigma_2(|\phi_\pi(N;x)-x_f|)
        \end{aligned}
    \end{equation*}
    and therefore $\bar V_N^0(x,x_f) \leq J_\pi(x) + \sigma_2(|\phi_\pi(N;x)-x_f|)$ by definition of $J_\pi(\cdot)$.
    
    The policy rollout is continuous at the origin because $f$ and $\pi$ are continuous on the invariant neighborhood $\chi$, and satisfies $\phi_\pi(N;0)=0$. Moreover, continuity of $f$, compactness of $\bbU$, and the finite horizon ensure local boundedness on $\bbX$. Thus, \cite[Prop.~B.25]{rawlingsModelPredictiveControl2017} provides a class-$\calK$ bound, which can be enlarged to $\sigma_\pi\in\calK_\infty$, satisfying $|\phi_\pi(N;x)|\leq\sigma_\pi(|x|)$ for all $x\in\chi$. 
    For all $a,b\geq0$, monotonicity of $\sigma_2$ gives
    \begin{equation*}
        \begin{aligned}
            \sigma_2(a+b)
            &\leq\sigma_2(2\max\{a,b\})\\
            &=\max\{\sigma_2(2a),\sigma_2(2b)\}\\
            &\leq\sigma_2(2a)+\sigma_2(2b).
        \end{aligned}
    \end{equation*}
    Applying this inequality and the triangle inequality yields
    \begin{equation*}
        \begin{aligned}
            \sigma_2(|\phi_\pi(N;x)-x_f|)
            &\leq\sigma_2(\sigma_\pi(|x|)+|x_f|)\\
            &\leq\sigma_2(2\sigma_\pi(|x|))+\sigma_2(2|x_f|).
        \end{aligned}
    \end{equation*}
    Consequently, for all $x\in\chi$ and $x_f\in\mathbb B_{\varepsilon_c}$,
    \begin{equation*}
        \bar V_N^0(x,x_f)\leq J_\pi(x)+\sigma_2(2\sigma_\pi(|x|))+\sigma_2(2|x_f|).
    \end{equation*}
    Recall that $J_\pi(x)\leq\sigma_1(|x|)$ for all $x\in\mathcal I_c$.
    The same argument gives $J_\pi(x_f)\leq\sigma_1(|x_f|)$ for $x_f\in\mathcal I_c$.
    Now consider $Z:=\chi\times(\mathbb B_{\varepsilon_c}\cap\mathcal I_c)$.
    The set $Z$ contains the origin in its interior and lies in $\calZ_N$, since the policy rollout is feasible for every pair in $Z$.
    Both $x$ and $x_f$ lie in $\mathcal I_c$.
    The bounds on $J_\pi$ and the definition of $V$ therefore give
    \begin{equation*}
        \begin{aligned}
            V(z)\leq{}&\sigma_1(|x|)+\sigma_2(2\sigma_\pi(|x|))\\
            &+\sigma_2(2|x_f|)+c_3\sigma_1(|x_f|).
        \end{aligned}
    \end{equation*}
    Define
    \begin{equation*}
        \begin{aligned}
            \sigma_3(s)&:=\sigma_1(s)+\sigma_2(2\sigma_\pi(s)),\\
            \sigma_4(s)&:=\sigma_2(2s)+c_3\sigma_1(s),\\
            \alpha_2(s)&:=2\max\{\sigma_3(s),\sigma_4(s)\}.
        \end{aligned}
    \end{equation*}
    These functions belong to $\calK_\infty$.
    For every $z\in Z$,
    \begin{equation*}
        \begin{aligned}
            V(z)
            &\leq\sigma_3(|x|)+\sigma_4(|x_f|)\\
            &\leq\tfrac12\alpha_2(|x|)+\tfrac12\alpha_2(|x_f|)\\
            &\leq\alpha_2(\max\{|x|,|x_f|\})\\
            &\leq\alpha_2(|z|).
        \end{aligned}
    \end{equation*}
    Since $V\geq0$ and $Z$ contains a neighborhood of zero, this bound shows that $V(0)=0$ and that $V$ is continuous at zero.

    We now extend this bound to all $z\in\calZ_N$ by establishing local boundedness of $V(z)$. Consider any fixed $R>0$. For all $z\in\calZ_N$ with $|z|\leq R$, the compactness of $\bbU$, continuity of $f(\cdot)$, and finite horizon $N$ imply that all feasible inputs and predicted states in the PG-MPC horizon are also within a bounded set. Continuity of $\ell(\cdot)$ and $V_f(\cdot)$ therefore ensures that $V_N^0(z)$ is bounded for all $z\in\calZ_N$ with $|z|\leq R$. \Cref{as:Jpi_locally_bounded} ensures that $J_{\pi}(x)$ is also locally bounded such that $V(z)$, defined as the summation of two locally bounded functions, is locally bounded. Proposition B.25 in \cite{rawlingsModelPredictiveControl2017} then provides a $\calK$ function upper bound valid on all of $\calZ_N$, which can be bounded above by a $\calK_\infty$ function; we continue to denote the resulting bound by $\alpha_2(\cdot)$.

    Therefore $V(z)$ is a Lyapunov function on the set $\calZ_N$, which is positive invariant from \cref{lem:posinv_and_welldef}, and the origin is asymptotically stable in $\calZ_N$ \cite[Thm.~2.13]{rawlingsModelPredictiveControl2017}. 

\end{proof}

\Cref{thm:stability} is a statement about the extended system \cref{eq:cl_sys_z}: the resulting $\calK\mathcal{L}$ bound is expressed in terms of the initial extended state $|z(0)|$, which includes the initial central point $x_f(0)$.
In closed loop, however, $x_f(0)$ is not a free initial condition, but is constructed from the physical initial state through the policy rollout $x_f(0)=\phi_\pi(N;x(0))$, so a more straightforward guarantee is one expressed in terms of $|x(0)|$ alone.


\begin{corollary}[Asymptotic stability with respect to $x$]\label{cor:stability_x0}
    If the assumptions of \cref{thm:stability} hold, 
    then there exists $\beta_x\in\calK\mathcal{L}$ such that, for each $x\in\bbX$,
    \begin{equation}\label{eq:stability_x0}
        |\psi_\kappa(k;x)| \leq \beta_x(|x|,k) \quad \forall k\in\bbI{0}{\infty}.
    \end{equation}
\end{corollary}
\vspace{0.3em}
\begin{proof}
    From \cref{lem:posinv_and_welldef}, we have that $\psi_\kappa(0;x)\in\calZ_N$ for each $x\in\bbX$.
    From \cref{thm:stability}, there exists $\beta\in\calK\mathcal{L}$ such that, for each $x\in\bbX$,
    \begin{equation}\label{eq:stability_x0_thm_bound}
        |\psi_\kappa(k;x)| \leq \beta(|\psi_\kappa(0;x)|,k) \quad \forall k\in\bbI{0}{\infty}.
    \end{equation}
    We now bound $|\psi_\kappa(0;x)|=|(x,\phi_\pi(N;x))|$ in terms of $|x|$. From \cref{as:three_stability_assumptions} and \cref{as:nonempty_intersection}, there exists $\sigma_1(\cdot)\in\calK_{\infty}$ such that
    $J_{\pi}(x)\leq \sigma_1(|x|)$ for all $x\in\mathcal{I}_c$.
    Since $0\leq J_\pi(x)\leq\sigma_1(|x|)$ near the origin, $J_\pi$ is continuous at zero and $J_\pi(0)=0$.
    \Cref{as:Jpi_locally_bounded} bounds $J_\pi$ on bounded subsets of $\bbX$, and $\bbX$ is closed by \cref{as:cont_f_ell_closed_compact}.
    Proposition B.25 in \cite{rawlingsModelPredictiveControl2017} therefore gives a class-$\calK$ comparison function that can be bounded above by a class-$\calK_\infty$ function $\alpha_J$, so that for all $x\in\bbX$, $J_\pi(x)\leq\alpha_J(|x|)$.
    Since $\ell(\cdot)\geq0$ by \cref{as:positive_definite_cost} and $\gamma=1$, the Bellman equation implies that $J_\pi(\cdot)$ is nonincreasing along rollouts of $\pi(\cdot)$.
    Combined with $J_\pi(\cdot)\geq\alpha_\ell(|\cdot|)$, which also follows from \cref{as:positive_definite_cost}, and the upper bound $\alpha_J(\cdot)$ we obtain $\alpha_\ell(|\phi_\pi(N;x)|) \leq J_\pi(\phi_\pi(N;x)) \leq J_\pi(x) \leq \alpha_J(|x|)$
    and therefore $|\phi_\pi(N;x)| \leq \alpha_\ell^{-1}(\alpha_J(|x|))$.

    Defining $\alpha_0(s) := s + \alpha_\ell^{-1}(\alpha_J(s))\in\calK_\infty$, we have that:
    \begin{equation*}
        |\psi_\kappa(0;x)| \leq |x| + |\phi_\pi(N;x)| \leq \alpha_0(|x|).
    \end{equation*}
    We use this bound in \cref{eq:stability_x0_thm_bound} to give
    \begin{equation*}
        |\psi_\kappa(k;x)| \leq \beta(\alpha_0(|x|),k) =: \beta_x(|x|,k) \quad \forall k\in\bbI{0}{\infty}.
    \end{equation*}
    Since $\alpha_0(|x|)$ is a $\calK$ function, we have that $\beta_x(\cdot)\in \calK\mathcal{L}$. 
\end{proof}


\section{Constructing terminal ingredients}\label{sec:constructing_terminal_ingredients}
Multiple practical constructions of terminal costs and terminal regions can be used to satisfy \cref{as:terminal_cost_and_region}.
In this section, we present two construction methods and show how they satisfy the required conditions.

\subsection{Lipschitz value function approximation}

While an exact representation of $J_{\pi}(x)$ is typically unavailable, an approximation of the cost-to-go is often accessible, e.g., the critic trained alongside the policy or a function approximator fitted to rollout data.
The first construction of terminal ingredients presented in this section is based on such an approximation, on which we make the following assumption.
\begin{assumption}[Value function approximation]\label{as:J_bound}
    An approximate value function $\tilde{J}_{\pi}:\bbX\rightarrow\bbR$ is available, $\tilde{J}_{\pi}(\cdot)$ is continuous, and there exists $\varepsilon_1>0$ such that
    {\small
    \begin{equation*}
        \bigl\lvert \bigl(J_{\pi}(x_1) - \tilde{J}_{\pi}(x_1)\bigr) - \bigl(J_{\pi}(x_2) - \tilde{J}_{\pi}(x_2)\bigr) \bigr\rvert \leq \varepsilon_1 \lvert x_1 - x_2 \rvert
    \end{equation*}
    }
    for all $x_1,x_2\in\bbX$.
\end{assumption}
\cref{as:J_bound} effectively requires that the difference between $J_{\pi}(x)$ and $\tilde{J}_{\pi}(x)$ is a Lipschitz continuous function. 
While \cref{as:J_bound} does not explicitly require that $J_{\pi}(x)$ is Lipschitz continuous, the approximate value function $\tilde{J}_{\pi}(x)$ is often required to be Lipschitz continuous (e.g., most function approximators are restricted to Lipschitz continuous functions). 
In this case, we are implicitly requiring $J_{\pi}(x)$ to be Lipschitz continuous in order to satisfy \cref{as:J_bound}. 

In contrast to previous work on using RL value functions in MPC \cite{reiterAC4MPCActorCriticReinforcement2026,chatzikiriakosLearningSoftConstrained2024}, \cref{as:J_bound} does not require that the absolute approximation error is bounded, i.e., we do not bound $\lvert J_{\pi}(x) - \tilde{J}_{\pi}(x)\rvert$ for all $x\in\bbX$. 
This fact is particularly important for approximate value functions trained via closed-loop (simulated) data, in which few samples are available in certain regions of the state-space.
In these cases, the absolute extrapolation error can become infinitely large for unbounded $\bbX$, but the worst-case value of $\varepsilon_1$ is conservatively bounded by the sum of the Lipschitz constants of $J_{\pi}(x)$ and $\tilde{J}_{\pi}(x)$. 

Based on the approximate value function $\tilde{J}_{\pi}(\cdot)$ and the design parameters $\rho>0$ and $\tau>0$, we define the terminal cost and, as introduced in \cref{subsec:pgmpc_framework}, the terminal constraint set with respect to the central point $x_f$ as:
\begin{subequations}\label{eq:lipschitz_ingredients}
    \begin{align}
        V_f(x,x_f) &:= \tilde{J}_{\pi}(x) - \tilde{J}_{\pi}(x_f) + \rho|x-x_f| \label{eq:lipschitz_Vf}\\
        \bbX_f(x_f) &:= \{x\in\bbX \mid |x-x_f| \leq \tau\} \label{eq:lipschitz_Xf}
    \end{align}
\end{subequations}
The following result shows that this construction satisfies \cref{as:terminal_cost_and_region} whenever the deviation penalty $\rho$ dominates the relative approximation error $\varepsilon_1$.

\begin{lemma}[Terminal ingredients via $\tilde J_\pi$]\label{prop:lipschitz_construction}
    If \cref{as:cont_f_ell_closed_compact,as:J_bound} hold, and $V_f(\cdot)$ and $\bbX_f(\cdot)$ are defined by \cref{eq:lipschitz_ingredients} with $\rho\geq \varepsilon_1$ and $\tau\geq 0$, then \cref{as:terminal_cost_and_region} holds.
\end{lemma}
\vspace{0.1cm}

\begin{proof}
    Adding $\rho|x-x_f|$ to both sides of the bound in \cref{as:J_bound} and rearranging, the definition of $V_f(\cdot)$ in \cref{eq:lipschitz_Vf} yields, for any $x,x_f\in\bbX$,
    \begin{equation}\label{eq:V_f_lipschitz_bound}
        V_f(x,x_f) \geq J_{\pi}(x) - J_{\pi}(x_f) + (\rho-\varepsilon_1)|x-x_f|.
    \end{equation}
    Since $\rho\geq \varepsilon_1$, this implies \cref{eq:terminal_cost_and_region_lower_bound}.
    Furthermore, $V_f(x_f,x_f) = 0$ by \cref{eq:lipschitz_Vf}, and $V_f(\cdot)$ is continuous since $\tilde{J}_{\pi}(\cdot)$ is continuous.
    Finally, for any $x_f\in\bbX$, the set $\bbX_f(x_f)$ in \cref{eq:lipschitz_Xf} contains $x_f$ and is compact, as it is the intersection of the closed set $\bbX$ (\cref{as:cont_f_ell_closed_compact}) with a closed ball around $x_f$.
\end{proof}

\begin{lemma}[Terminal ingredients via $\tilde J_\pi$ for stability]\label{prop:lipschitz_construction_stab}
    If \cref{as:cont_f_ell_closed_compact,as:J_bound} hold, $J_{\pi}(x)$ is Lipschitz continuous, and $V_f(\cdot)$ and $\bbX_f(\cdot)$ are defined by \cref{eq:lipschitz_ingredients} with $\rho> \varepsilon_1$ and $\tau> 0$, then \cref{as:three_stability_assumptions,as:upper_bound_Vf,as:nonempty_intersection,as:Jpi_locally_bounded} hold.
\end{lemma}
\vspace{0.1cm}

\begin{proof}
    For Lipschitz continuous $J_{\pi}(x)$, there exists $L>0$ such that $J_{\pi}(x)-J_{\pi}(x_f)\leq L|x-x_f|$ for all  $x,x_f\in\bbX$.
    With $\rho > \varepsilon_1$, there exists $c_1:=(\rho-\varepsilon_1)/L>0$ such that \cref{eq:V_f_lipschitz_bound} becomes $V_f(x,x_f) \geq J_{\pi}(x) - J_{\pi}(x_f) + c_1L|x-x_f|$.
    Thus, \cref{as:three_stability_assumptions} holds with $\sigma_1(s)=Ls$. By applying the opposite direction of \cref{as:J_bound}, we have that for any $x,x_f\in\bbX$, $V_f(x,x_f) \leq J_{\pi}(x) - J_{\pi}(x_f) + (\rho + \varepsilon_1)|x-x_f|$, thereby satisfying \cref{as:upper_bound_Vf} with $\sigma_2(s)=(\rho + \varepsilon_1)s$. 
    For $\varepsilon_c = \tau /2$ we have that if $|x_f|\leq \varepsilon_c$ and $|x|\leq \varepsilon_c$, then $|x-x_f|\leq |x_f| + |x| \leq \tau$. 
    Thus, $\mathbb{B}_{\varepsilon_c} \subseteq \bbX_f(x_f)$ for all $x_f\in\mathbb{B}_{\varepsilon_c}$, 
    and $\mathcal{I}_c$ defined in \cref{as:nonempty_intersection} satisfies $\mathbb{B}_{\varepsilon_c}\subseteq \mathcal{I}_c$. Since $\varepsilon_c >0$, \cref{as:nonempty_intersection} holds. \cref{as:Jpi_locally_bounded} is immediate from Lipschitz continuity of $J_{\pi}(x)$. 
\end{proof}

\begin{remark}[Adjutable $\tau$]
    Note that $\tau >0$ is only required near the origin to satisfy \cref{as:nonempty_intersection}, while $\tau=0$ trivial satisfies \cref{as:three_stability_assumptions,as:upper_bound_Vf}. We can therefore adjust $\tau$ accordingly, using $\tau=0$ for values of $x_f$ that are far from the origin (where Lipschitz continuity may not hold or value function approximations are poor) and $\tau >0$ only near the origin (where local Lipschitz continuity is sufficient). Thus, we have $\bbX_f(x,x_f) :=\{x\in\bbX \mid |x-x_f|\leq \tau(x_f) \}$ with some function $\tau:\bbX\rightarrow\bbR_{\geq 0}$. 
\end{remark}

\subsection{Taylor expansion}

In this section, we propose an alternative construction of the terminal ingredients based on a first-order Taylor expansion of $J_\pi(x) - J_\pi(x_f)$ around the central point $x_f$.
A higher-order extension is discussed at the end of this section.

We make the following smoothness assumption on the value function.

\begin{assumption}[Smoothness of value function]\label{as:J_smooth}
    The value function $J_\pi$ is twice continuously differentiable on an open convex set $\Omega \supseteq \bbX$, and there exists $L_{2} > 0$ such that
    \begin{equation*}
        \left\|\nabla^{2} J_\pi(x)\right\| \leq L_{2} \quad \forall\, x \in \Omega,
    \end{equation*}
    where $\|\cdot\|$ denotes the operator norm of the Hessian induced by the Euclidean norm.
\end{assumption}

\vspace{0.1cm}
\noindent We define the degree-one Taylor polynomial of $J_\pi(x) - J_\pi(x_f)$ around $x_f$ as $T_1(x, x_f) := \nabla J_\pi(x_f)^\top (x - x_f)$.
Note that $T_1(x_f, x_f) = 0$ by construction.
The terminal cost is then defined as $V_f(x, x_f) := T_1(x, x_f) + \rho\,|x - x_f|^2$.
The terminal constraint set is defined as a ball around $x_f$ with radius $\tau > 0$:
\begin{equation*}
    \bbX_f(x_f) := \{x\in\bbX \mid |x - x_f| \leq \tau\}.
\end{equation*}

\begin{lemma}[First-order Taylor terminal ingredients]\label{lem:taylor_terminal_cost}
    Suppose \cref{as:J_smooth} holds, $\bbX$ is closed, and $\rho \geq L_2/2$.
    Then \cref{as:terminal_cost_and_region} holds.
\end{lemma}
\vspace{0.1cm}
\begin{proof}
    Since $J_\pi$ is twice continuously differentiable by \cref{as:J_smooth}, its gradient is continuous, and hence $V_f(\cdot)$ is continuous on $\bbX\times\bbX$.
    Moreover, for any $x_f\in\bbX$, the set $\bbX_f(x_f)$ contains $x_f$ and is a subset of $\bbX$ by construction.
    It is also compact: since $\bbX$ is closed, $\bbX_f(x_f)$ is a closed subset of the compact ball $\{x\in\bbR^n\mid |x-x_f|\leq\tau\}$.

    We first verify that $V_f(x_f, x_f) = 0$, which follows immediately from $T_1(x_f,x_f)=0$ and $|x_f - x_f|=0$.

    We now establish the lower bound in \cref{as:terminal_cost_and_region}.
    Since $\Omega$ is convex and contains $\bbX$, the line segment from $x_f$ to any $x\in\bbX$ lies in $\Omega$. By Taylor's theorem with integral remainder applied on this segment, for any $x, x_f \in \bbX$:
    \begin{equation}\label{eq:taylor_expansion}
        J_\pi(x) - J_\pi(x_f) = T_1(x, x_f) + \mathcal{R}_{2}(x, x_f)
    \end{equation}
    where, by \cref{as:J_smooth}, the remainder satisfies
    \begin{equation}\label{eq:taylor_remainder_bound}
        |\mathcal{R}_{2}(x,x_f)| \leq \frac{L_{2}}{2}\,|x - x_f|^{2}.
    \end{equation}
    Substituting \cref{eq:taylor_expansion} into the definition of $V_f(x,x_f)$, we obtain for any $x \in \bbX_f(x_f)$:
    \begin{equation*}
        V_f(x,x_f) - \bigl(J_\pi(x) - J_\pi(x_f)\bigr) = \rho\,|x - x_f|^2 - \mathcal{R}_{2}(x, x_f).
    \end{equation*}
    Applying the bound in \cref{eq:taylor_remainder_bound}:
    \begin{equation*}
        V_f(x,x_f) - \bigl(J_\pi(x) - J_\pi(x_f)\bigr) \geq \left(\rho - \frac{L_{2}}{2}\right)|x - x_f|^2.
    \end{equation*}
    Since $\rho \geq L_2/2$, this implies \cref{eq:terminal_cost_and_region_lower_bound}.
\end{proof}

Although the construction above requires evaluating the exact gradient $\nabla J_\pi(x_f)$, the same guarantee can be retained when only an approximate gradient is available.
\begin{assumption}[Gradient approximation]\label{as:gradient_approximation}
    A continuous approximation $\tilde\nabla J_\pi:\bbX\rightarrow\bbR^n$ of the gradient vector field $\nabla J_\pi$ is available, and there exists $\varepsilon_\nabla\geq0$ such that
    \begin{equation*}
        |\nabla J_\pi(x)-\tilde\nabla J_\pi(x)|
        \leq\varepsilon_\nabla
        \quad \forall x\in\bbX.
    \end{equation*}
\end{assumption}

Define the approximate first-order Taylor model and the corresponding terminal cost as
\begin{subequations}\label{eq:approx_gradient_terminal_ingredients}
\begin{align}
    \widetilde T_1(x,x_f)
    &:=
    \tilde\nabla J_\pi(x_f)^\top(x-x_f),
    \label{eq:approx_gradient_taylor_model}\\
    V_f(x,x_f)
    &:=
    \widetilde T_1(x,x_f)
    +\varepsilon_\nabla|x-x_f|
    +\rho|x-x_f|^2.
    \label{eq:approx_gradient_terminal_cost}
\end{align}
\end{subequations}

\begin{lemma}[Approximate-gradient Taylor terminal ingredients]\label{lem:approx_gradient_terminal_cost}
    Suppose \cref{as:J_smooth,as:gradient_approximation} hold, $\bbX$ is closed, and $\rho\geq L_2/2$.
    Then the terminal cost in \cref{eq:approx_gradient_terminal_cost}, together with the same terminal region as the exact-gradient construction, satisfies \cref{as:terminal_cost_and_region}.
\end{lemma}
\vspace{0.1cm}
\begin{proof}
    Continuity of $\tilde\nabla J_\pi$ implies continuity of the terminal cost, and \cref{eq:approx_gradient_terminal_cost} gives $V_f(x_f,x_f)=0$.
    The terminal region is unchanged, so its containment and compactness properties follow as in the proof of \cref{lem:taylor_terminal_cost}.

    For any $x,x_f\in\bbX$, the gradient-error bound and the Cauchy--Schwarz inequality give $T_1(x,x_f) \leq \widetilde T_1(x,x_f)+\varepsilon_\nabla|x-x_f|$.
    Combining this inequality with \cref{eq:taylor_expansion,eq:taylor_remainder_bound} yields
    \begin{equation*}
        J_\pi(x)-J_\pi(x_f)
        \leq
        \widetilde T_1(x,x_f)
        +\varepsilon_\nabla|x-x_f|+\frac{L_2}{2}|x-x_f|^2.
    \end{equation*}
    Therefore, for every $x\in\bbX_f(x_f)$,
    \begin{equation*}
        V_f(x,x_f)
        -\bigl(J_\pi(x)-J_\pi(x_f)\bigr)
        \geq
        \left(\rho-\frac{L_2}{2}\right)|x-x_f|^2.
    \end{equation*}
    Since $\rho\geq L_2/2$, this implies \cref{eq:terminal_cost_and_region_lower_bound}.
\end{proof}

The additional term $\varepsilon_\nabla|x-x_f|$ is the worst-case correction for the gradient approximation error and vanishes when the gradient is exact.

\begin{remark}[Higher-order approximations]
    The Taylor construction can also be extended by retaining higher-order terms, assuming $J_\pi$ is continuously differentiable as many times with a bounded derivative. In this case, the deviation penalty is of corresponding order:  $V_f(x,x_f):=T_q(x,x_f)+\rho|x-x_f|^{q+1}$ in which $T_q(x,x_f)$ is an exact $q$-th order Taylor expansion of $J_{\pi}(x)$ around $x_f$. Higher-order models can reduce the local truncation error, but require bounds on higher derivatives and generally result in a more complicated, potentially nonconvex terminal cost.
    For this reason, the first-order construction provides the simplest practical instance of the method.
\end{remark}


\section{Numerical Examples}

This section presents two numerical examples illustrating how PG-MPC addresses two well-known challenges in designing terminal ingredients.
The first is infeasibility when the terminal region around the steady state cannot be reached within the prediction horizon (Example 1).
The second arises when dynamic operation performs significantly better than even the optimal steady state (Example 2).

\subsection*{Example 1: Obstacle Avoidance}
This example considers the loss of feasibility that can occur when steady-state terminal ingredients are used with a short prediction horizon.
We consider a two-dimensional point-mass system with dynamics $x^+ = x + 0.2u$,
where $x\in\bbR^2$ is the position and $u\in\bbR^2$ is the velocity input.
The input is constrained by $\|u\|_2\leq 1$.
The stage cost is $\ell(x,u) = \| x - x^*\|_2^2$ where $x^*=(9,9)$ is the target position.
The state is constrained to the workspace $[0,10]^2$ and must avoid five square obstacles of width $2$, so it must remain in the set
$\bbX = \{x\in[0,10]^2 \mid \|x-\bar x_j\|_\infty\geq 1,\ j=1,\dots,5\}$,
where the obstacle centers are $\bar x_1=(7,7)$, $\bar x_2=(5,7)$, $\bar x_3=(3,7)$, $\bar x_4=(7,5)$, and $\bar x_5=(7,3)$.
The objective is to steer the system from $x^i=(2,2)$ to the target while minimizing the infinite-horizon cost.
We restrict the prediction horizon to $N=10$.

\begin{figure}
    \centering
    \includegraphics[width=0.36\textwidth]{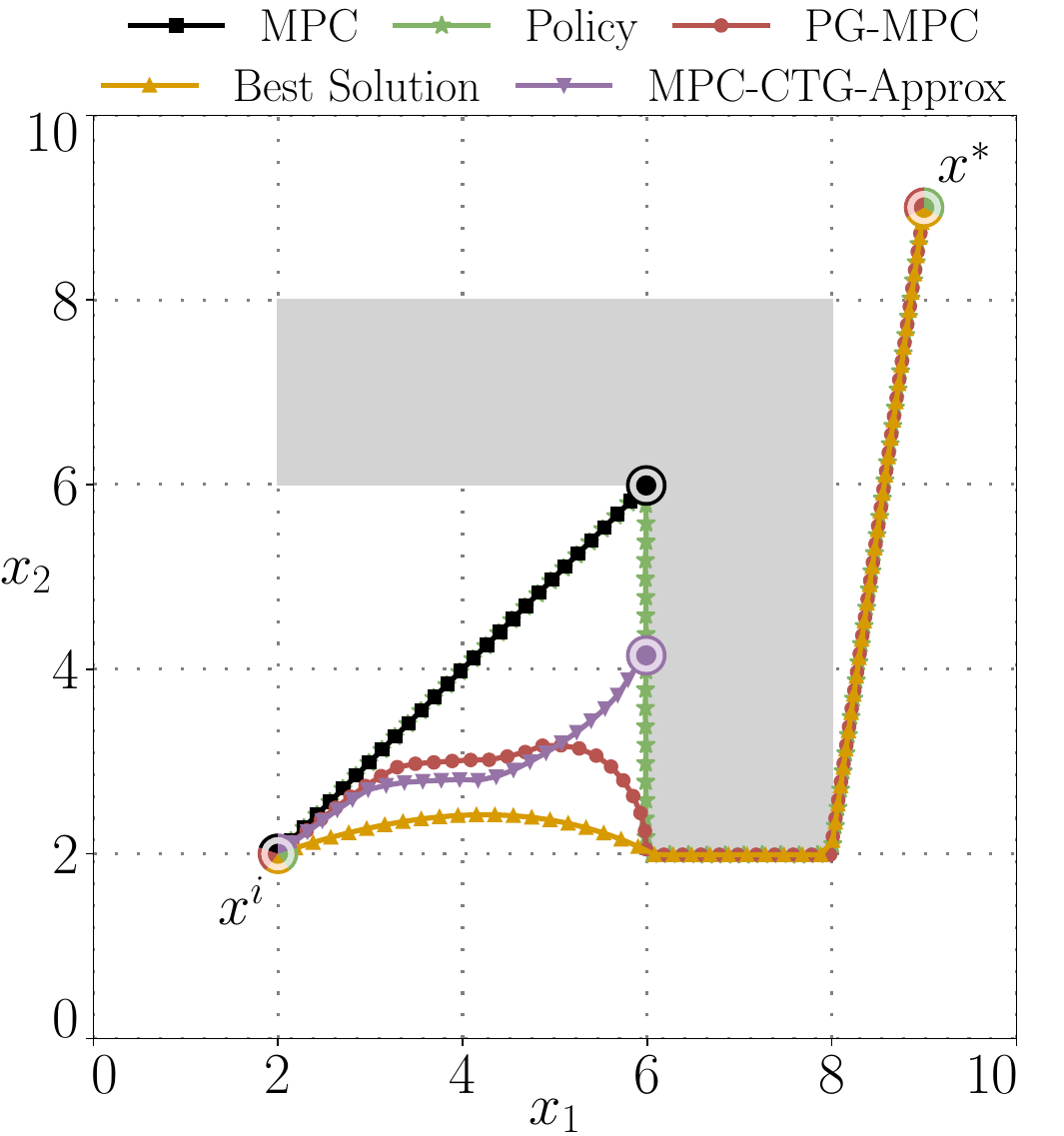}
    \caption{
        Closed-loop trajectories for standard MPC (black), the heuristic policy (green), MPC-CTG-Approx (purple), Best Solution (yellow), and PG-MPC (red). The obstacles are shown in grey.
    }
    \label{fig:obstacle_avoidance}
\end{figure}

We first consider a standard MPC controller that minimizes the sum of stage costs over $N$ steps, subject to the system dynamics and constraints, but without terminal ingredients.
Its closed-loop trajectory is shown in black in \cref{fig:obstacle_avoidance}.
The short horizon makes the controller myopic: it initially moves directly toward the target without accounting for the longer route required to avoid the obstacles.
It eventually becomes stuck near an obstacle and fails to reach the target.
Since the stage cost remains positive, its infinite-horizon cost diverges.

To address this myopia, one could introduce terminal ingredients around the target $x^*$, which is the optimal steady state.
A standard MPC design would define a terminal region around $x^*$, within which a local controller can stabilize the system while satisfying the constraints, and require the predicted terminal state to enter this region.
In this example, the input bound and obstacles prevent any admissible trajectory from reaching such a region from $x^i$ within $N=10$ steps.
Thus, although standard terminal ingredients can be constructed locally, using them with this prediction horizon makes the MPC problem infeasible at the initial state.

As a source of long-term guidance, we use a simple heuristic policy $\pi(\cdot)$ based on a bug algorithm.
The policy moves directly toward the target whenever the path is clear; when blocked, it moves counter-clockwise around the obstacle until a direct path becomes available.
Its trajectory is shown in green in \cref{fig:obstacle_avoidance}.
The policy reaches the target from $x^i$, but does not follow the cost-minimizing route.

A PG-MPC controller is then designed with the same horizon and constraints, but with terminal ingredients derived from the heuristic policy.
To construct the terminal cost, we approximate the policy value function $J_\pi(\cdot)$ by simulating the heuristic policy from 1000 initial conditions on a uniformly spaced grid in $\bbX$ and computing the resulting closed-loop costs.
A neural network with three hidden layers, each containing 32 neurons with $\tanh$ activation functions, is trained on these samples.
We denote the resulting value-function approximation by $\tilde J_\pi(\cdot)$.
The terminal cost and region are defined as in \eqref{eq:lipschitz_ingredients}, with $\rho=35$ and $\tau=1$.
The value-function approximation provides information about the cost beyond the prediction horizon, while the deviation penalty compensates for errors in the approximation.
Consequently, PG-MPC (red in \cref{fig:obstacle_avoidance}) begins moving around the obstacles from the first time steps instead of following the myopic path taken by standard MPC.

For comparison, the yellow trajectory in \cref{fig:obstacle_avoidance} is the best solution found by numerically solving the finite-horizon optimal control problem over 150 steps\footnote{The horizon is chosen sufficiently long to allow an admissible control sequence to steer the system from the initial state $x^i$ to the target $x^*$.} using multiple initializations.
The resulting trajectory serves as a useful approximation of the infinite-horizon optimum.
PG-MPC reaches the target along a lower-cost trajectory than the heuristic policy, with a total cost only $5.6\%$ above that of the best solution found.

Finally, we consider MPC-CTG-Approx, which augments standard MPC with the value-function approximation $\tilde J_\pi(x)$ as its terminal cost, but uses neither a terminal region nor a deviation penalty.
Approximation errors can make some terminal states appear less costly than they are under the policy.
The resulting trajectory, shown in purple in \cref{fig:obstacle_avoidance}, initially moves around the obstacles but soon becomes stuck and fails to reach the target.
In PG-MPC, the terminal region and deviation penalty are designed to mitigate these effects, with the penalty acting as a regularization term around the policy-derived terminal center.

\subsection*{Example 2: Energy Management}
In this example, we analyze an optimal control problem in which the optimal steady state is not desirable.
Consider an energy system with two batteries that coordinate with the grid to satisfy demand while minimizing costs under a time-varying energy price.
The two batteries have different characteristics: a small battery with high efficiency and a large battery with lower efficiency but higher capacity.
Let $x_1(k)$ and $x_2(k)$ denote the energy stored in the small and large batteries, respectively, and write $x_b:=(x_1,x_2)$ for the battery-state components of the full state.
The system dynamics are $x_i(k+1) = x_i(k) + \eta_i u_{i+1}(k) - \eta_i^{-1}u_{i+3}(k)$ for $i\in\{1,2\}$.
Inputs $u_2(k)$ and $u_3(k)$ represent the energy drawn from the grid to charge the small and large batteries, while $u_4(k)$ and $u_5(k)$ represent the energy discharged from the small and large batteries to satisfy demand.
One more input, $u_1(k)$, represents the energy drawn from the grid to satisfy the demand directly.
Finally, $\eta_1$ and $\eta_2$ are the efficiencies of the small and large batteries, respectively, set to $\eta_1=0.99$ and $\eta_2=0.95$.
At each time step, the system incurs a stage cost defined as the cost of energy drawn from the grid, $\ell(x,u) = \big(u_1(k) + u_2(k) + u_3(k)\big)p(k)$,
where $p(k)$ represents the time-varying price of energy drawn from the grid.
The energy price $p(k)$ introduces time-varying dynamics; to fit the time-invariant framework in \cref{eq:f}, we augment the state with the time index $k$.
The full state is thus defined as $x(k) = (x_1(k),\, x_2(k),\, k)$.
The system must satisfy the demand constraint $u_1(k)+u_4(k)+u_5(k)=E^{ref}$, battery bounds $0\leq x_1(k)\leq2400$ and $0\leq x_2(k)\leq33600$, and input bounds $0\leq u_i(k)\leq100$ for $i=1,\dots,5$.
Here, $E^{ref}=40$ is the constant energy demand that must be met at each time step by the combination of grid energy and battery discharges.
The system is simulated over a 24-day operating horizon with a sampling time of $\Delta t = 0.5$ hours, yielding $1152$ time steps.
The objective is to minimize the total cost of energy purchased from the grid over the operating horizon while satisfying the demand and constraints at each time step.

\begin{figure}
    \centering
    \includegraphics[width=0.5\textwidth]{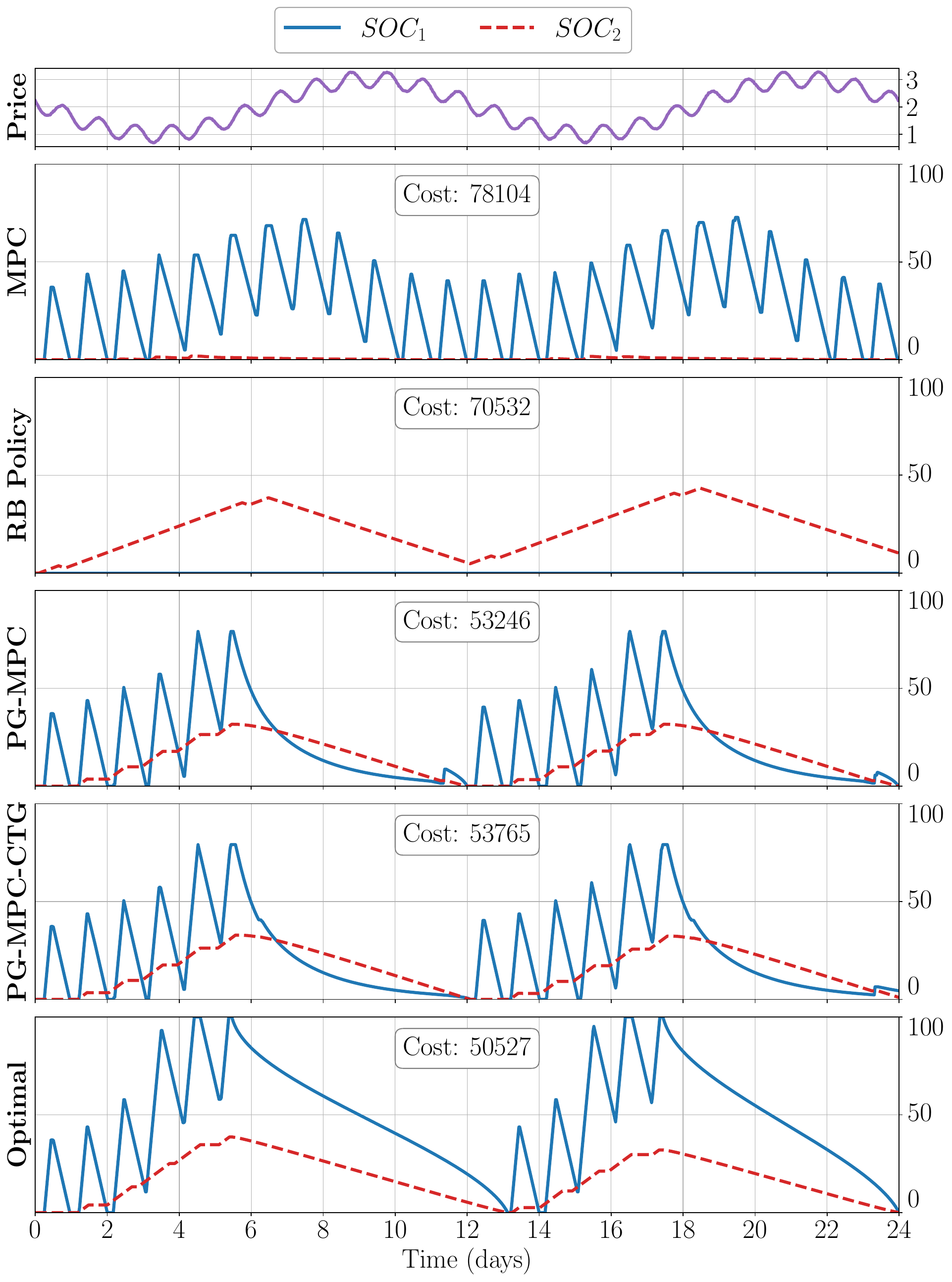}
    \caption{Simulation results for the energy management example over a 24-day horizon. The top panel shows the time-varying energy price $p(k)$. The five lower panels compare the normalized battery-state trajectories, $100x_1/2400$ and $100x_2/33600$, under standard MPC, the rule-based policy, PG-MPC, PG-MPC with exact cost-to-go (PG-MPC-CTG), and the full-horizon optimal solution. Each controller panel reports its incurred total cost.}
    \label{fig:energy_management}
\end{figure}

Any steady state requires constant battery energy levels, precluding the load shifting needed to exploit the time-varying price structure.
Consequently, designing terminal costs and constraints around any steady state would be inadequate for this problem.

A standard MPC formulation that minimizes the stage cost $\ell(x,u)$ over a prediction horizon of $N=48$ steps (one day), subject to the system dynamics and constraints, is considered.
The simulated closed-loop trajectory of this MPC controller is shown in \cref{fig:energy_management}.
This controller fails to effectively utilize the batteries, resulting in high operational costs.
In particular, the MPC is myopic, as it almost never charges the large battery.
The small battery is preferred in the limited prediction horizon that it considers, as it is more efficient.

We design a rule-based guiding policy $\pi(\cdot)$ that controls only the large battery, with decisions based solely on the current energy price $p(k)$.
When $p(k)<\bar{p}$, the policy charges the large battery at a fixed rate while satisfying demand from the grid, using $\pi(x)=(E^{ref},0,\bar{u}_3,0,0)$.
When $p(k)\geq\bar{p}$, it discharges the large battery and draws any shortfall from the grid, using $\pi(x)=(E^{ref}-u_5,0,0,0,u_5)$.
Here, $\bar{p}=2$ is the price threshold, $\bar{u}_3=50$ is the fixed charging rate, and $u_5 = \min(E^{ref}, x_2(k))$.

PG-MPC uses the same prediction horizon and constraints as standard MPC, with the rule-based policy determining the terminal-region center $x_f$.
Let $x_{f,b}:=(x_{f,1},x_{f,2})$ denote the battery-state components of this center.
The terminal cost and region are defined as in \eqref{eq:lipschitz_ingredients}, with $\rho=1.5$, $\tau=1680$ and without a value function approximation ($\tilde{J}_{\pi}(x)=0$).
The terminal cost penalizes deviations from the policy-generated center rather than evaluating the guiding policy's exact cost-to-go.
Through the policy-generated terminal center, PG-MPC overcomes the myopia of standard MPC while retaining its ability to optimize over the short prediction horizon.

We also consider PG-MPC with exact cost-to-go (PG-MPC-CTG), which uses the same prediction horizon, constraints, and terminal region but replaces the penalty terminal cost with $V_f^{\mathrm{CTG}}(x,x_f) = J_\pi(x) - J_\pi(x_f)$.
Evaluated using the realized future prices, PG-MPC-CTG serves as an oracle benchmark: these prices are generally unavailable online, and embedding the policy rollouts needed to evaluate $J_\pi$ makes the optimization problem computationally demanding.

The closed-loop trajectories in \cref{fig:energy_management} show that both PG-MPC and PG-MPC-CTG effectively utilize the batteries and substantially reduce the cost relative to standard MPC and the rule-based policy.
PG-MPC incurs a cost of $53246$, while PG-MPC with exact cost-to-go incurs $53765$, a difference of less than $1\%$.
The corresponding costs are, respectively, $5.4\%$ and $6.4\%$ above the full-horizon optimum of $50527$.
Thus, with appropriately selected $\rho$ and $\tau$, PG-MPC closely reproduces the performance obtained using the exact cost-to-go without requiring future price information or the expensive cost-to-go evaluation.

\section*{References}
\bibliographystyle{IEEEtran}
\bibliography{references}

\begingroup
\makeatletter
\def\@IEEEBIOskipN{1\baselineskip}
\makeatother
\begin{IEEEbiography}
[{\includegraphics[width=1in,height=1.25in,clip,keepaspectratio]{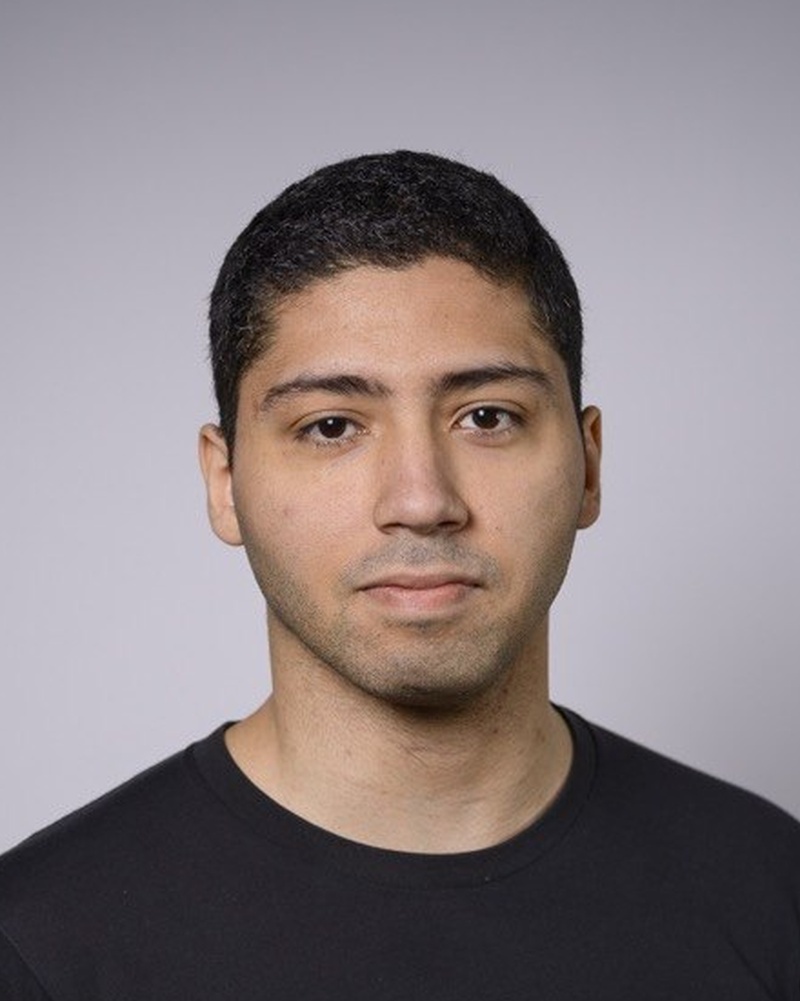}}]{Salim Msaad}
    received the B.Sc. and M.Sc. degrees in automation and control engineering from Politecnico di Milano, Italy, in 2020 and 2023, respectively. He is currently pursuing the Ph.D. degree at Delft University of Technology, The Netherlands. His research focuses on data-driven control methods for agricultural and energy systems.
\end{IEEEbiography}

\begin{IEEEbiography}
[{\includegraphics[width=1in,height=1.25in,clip,keepaspectratio]{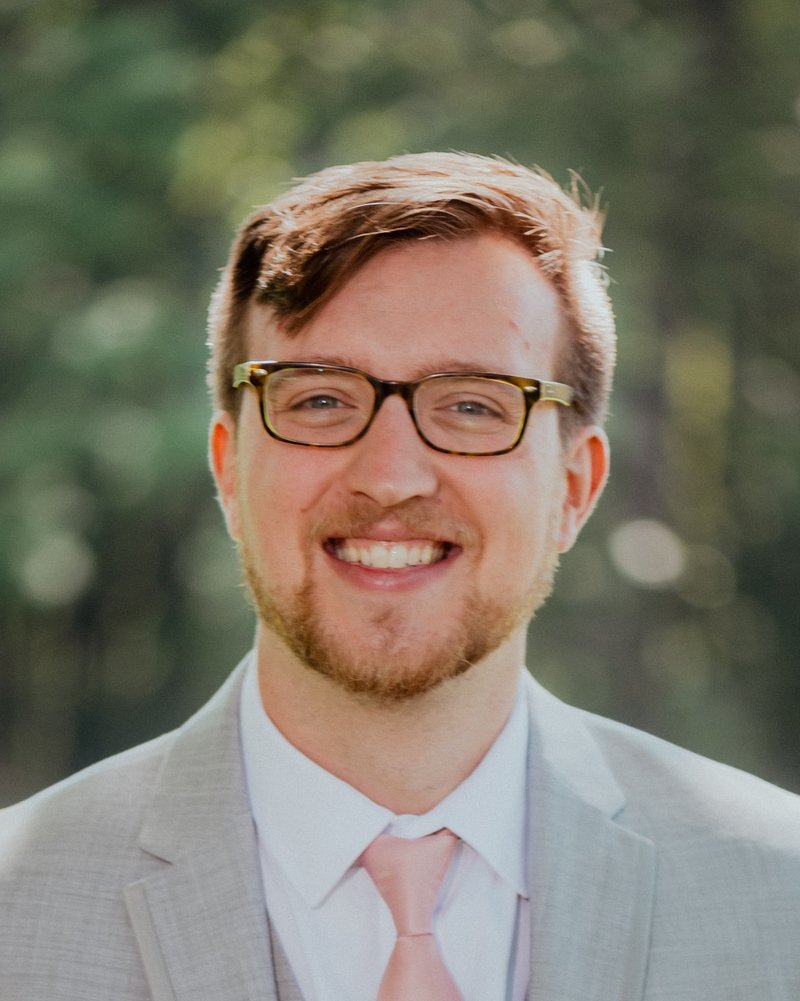}}]{Robert D. McAllister}
	received the Bachelor of Chemical Engineering degree from the University of Delaware in 2017 and the Ph.D. degree in Chemical 
	Engineering from the University of California, Santa Barbara in 2022. He spent six months as a postdoctoral researcher in the Delft Center for Systems and Controls (DCSC). He is currently an assistant professor in the DCSC at TU Delft. 
    His research interests include model predictive control (MPC) under uncertainty, stochastic and distributional robustness, economic MPC, mixed-integer MPC, and closed-loop scheduling, with applications in process, energy, and agricultural systems. 
\end{IEEEbiography}
\endgroup

\end{document}